\IfFileExists{IEEEtran.cls}{%
  \documentclass[10pt,journal]{IEEEtran}%
  \newcommand{\WITHIEEETRAN}{1}%
}{%
  \documentclass[10pt,twocolumn]{article}%
  \usepackage[letterpaper,top=0.75in,bottom=1in,left=0.625in,right=0.625in,columnsep=0.2in]{geometry}%
  \usepackage{mathptmx}%
  \usepackage{titlesec}%
  \titleformat{\section}{\centering\normalsize\scshape}{\Roman{section}.}{0.6em}{}%
  \titleformat{\subsection}{\normalsize\itshape}{\Alph{subsection}.}{0.6em}{}%
  \titleformat{\subsubsection}{\normalsize\itshape}{\arabic{subsubsection})}{0.6em}{}%
  \titlespacing*{\section}{0pt}{1.2em}{0.6em}%
  \titlespacing*{\subsection}{0pt}{0.9em}{0.4em}%
  \setlength{\parindent}{1em}%
  \usepackage{fancyhdr}\pagestyle{fancy}\fancyhf{}\fancyhead[L]{\footnotesize Niketan et al.: Settlement-Safe Serverless Compute (preprint)}\fancyhead[R]{\footnotesize\thepage}%
}
\usepackage[T1]{fontenc}
\usepackage[utf8]{inputenc}
\usepackage{amsmath,amssymb,amsthm}
\usepackage{booktabs}
\usepackage{graphicx}
\graphicspath{{figures/}{../figures/}}
\usepackage{xcolor}
\usepackage{tikz}
\usetikzlibrary{arrows.meta,positioning,shapes.geometric,fit,calc}
\usepackage{listings}
\usepackage{url}
\usepackage{microtype}
\usepackage{enumitem}
\usepackage{multirow}
\usepackage{array}
\usepackage{threeparttable}
\usepackage{tcolorbox}
\usepackage[hidelinks]{hyperref}
\usepackage[capitalise,noabbrev]{cleveref}

\definecolor{dblue}{HTML}{2a78d6}
\definecolor{dorange}{HTML}{eb6834}
\definecolor{daqua}{HTML}{1baf7a}
\definecolor{dviolet}{HTML}{4a3aa7}
\definecolor{dgray}{HTML}{52514e}
\definecolor{dpale}{HTML}{f3f2ee}

\newtheorem{finding}{Finding}

\providecommand{\appendices}{\appendix}
\newcommand{\dyson}{Dyson}
\newcommand{\inv}[1]{\textsc{#1}}
\newcommand{\code}[1]{\texttt{#1}}



\begin{document}

\title{Settlement-Safe Serverless Compute:\\ Verifying Exactly-Once Metering in \dyson{}, and Where It Still Over-Bills}

\ifdefined\WITHIEEETRAN
\author{Nripesh~Niketan,~Vaatsalya~Shrivastva,~Bhushan~Srivastava,~and~Sushant~Mishra%
\thanks{The authors are with CrossGL. Corresponding author: Nripesh Niketan (e-mail: nripesh@crossgl.net).}%
\thanks{Preprint, October 2026. This version has not been peer reviewed.}}
\markboth{Niketan \MakeLowercase{\textit{et al.}}: Settlement-Safe Serverless Compute}%
{Niketan \MakeLowercase{\textit{et al.}}: Settlement-Safe Serverless Compute}
\maketitle
\else
\author{Nripesh Niketan, Vaatsalya Shrivastva, Bhushan Srivastava, and Sushant Mishra\\ CrossGL\\ Corresponding author: \texttt{nripesh@crossgl.net}}
\date{Preprint, October 2026}
\twocolumn[\maketitle]
\fi

\begin{abstract}
Metered serverless compute promises to bill only what a job consumes, yet the mechanisms that make such a bill \emph{correct} under crashed controllers, lost responses and eventually consistent provider APIs are rarely described, let alone verified. We analyse \dyson{}, a production service that runs bounded Python workloads as single Cloud~Run~Jobs on fixed CPU and NVIDIA~L4 profiles and settles measured usage against an external credit ledger. \dyson{} reserves a credit ceiling before launch, binds one provider execution to the job by a private identity, and freezes an immutable \emph{settlement intent} from provider timing before it moves money. We extract the protocol from the shipped code, formalise it in TLA$^+$ and an executable model and exhaustively verify nine invariant families plus liveness over all 7{,}333 reachable states: a job is charged at most once and only for a provider-recorded execution in every configuration, and every job settles under five stated assumptions, each load-bearing one yielding a counterexample when removed. The analysis exposes two gaps that 600 unit tests had not caught. Measurements on the production channel, joined with the provider's execution and task records, put settlement at about 0.35~s of control-plane work per settlement and expose a third gap, in the metering itself: \dyson{} anchors on the time a task was \emph{scheduled}, not started, so an account pays for 60--88~s of provisioning per job, a third to two thirds more than the one-minute minimum, and for cancellations that never ran. We derive design rules for metered job services on at-least-once cloud primitives.

\end{abstract}

\ifdefined\WITHIEEETRAN
\else
\fi

\section{Introduction}
\label{sec:intro}

Serverless platforms sell computation by the unit consumed: a function invocation, a vCPU-second, a GiB-second, a GPU-second. The economic appeal is well documented~\cite{jonas2019berkeley,schleiersmith2021what}, and so are the performance pitfalls---cold starts, limited execution time, and the gap between advertised and delivered resources~\cite{wang2018peeking,shahrad2020serverless,scheuner2020faas}. Comparatively little has been written about the \emph{bill} itself: the control-plane machinery that turns an execution on somebody else's infrastructure into a debit on a customer's account, and the guarantees that machinery can honestly make when the controller crashes, a response is lost, the provider's API reports a terminal counter before a terminal timestamp, or the customer's code fails, stalls or is cancelled halfway. A decade ago Jellinek et al.\ argued that cloud billing systems deserve research attention in their own right~\cite{jellinek2014billing}; the intervening growth of pay-per-use compute has made the argument more pressing, not less.

This article reports on \dyson{}, a small production service built by CrossGL that resells isolated CPU and GPU compute by the minute. A customer submits a bounded Python workload (source text or a serialised callable), optionally declares memory, parallelism and GPU intent, and receives a credit \emph{ceiling} before anything runs. \dyson{} routes the job to the smallest compatible one of four fixed Cloud~Run~Jobs profiles---three CPU shapes and one with an NVIDIA~L4---executes it once in a credential-free container, and is designed to bill \emph{only measured compute} against an external credit ledger shared with the company's other products. Whether it does is the question of this paper, and the answer has two parts: the settlement protocol is correct, and the measurement it settles is not. The first generally available (GA) package, \code{crossgl-dyson} 1.0.1, was published on 31~August~2026~\cite{crossgl2026dyson}.

\dyson{} is interesting not because its routing is sophisticated---it is deliberately a four-rule ``smallest compatible shape'' policy---but because of what it took to make the metering trustworthy. The service replaced an earlier design in which work ran on a shared fleet of long-lived virtual machines and the \emph{client} measured wall-clock time and deducted its own credits; we show with a small model that it violated three properties any metered service must have: compute could go unbilled, a retry could charge twice, and the billed duration was never the provider's. The redesign inverted the trust relationship: billing authority moved to the server, and the server in turn treats the cloud provider's execution timestamps as the \emph{only} admissible evidence of consumed compute. The resulting protocol---which we call \emph{reserve--execute--reconcile}---has a familiar skeleton (escrow-style holds, compensating actions, idempotent operations) but an unusual amount of detail at the seams: a private launch identity that binds one Firestore document to one Cloud~Run execution and one result object; a create-only result envelope and a publication grace; an ``exhaustive absence'' rule under which a hold is released without an execution only after a bounded listing \emph{and} a launch grace; an immutable \emph{settlement intent} frozen in the transaction that moves the job to \code{settling}, so that a crash between the Ledger call and the terminal write can only replay a frozen decision; and a read-only audit that must return \code{clear} before a release is approved.

\paragraph*{Contributions}
\begin{enumerate}[leftmargin=1.4em,itemsep=2pt]
\item A description of the shipped protocol precise enough to be checked against the code (\cref{sec:design}).
\item A finite transition system in which every step is one durable action of the real system and processes may stop between any two steps, verified exhaustively (nine invariant families plus liveness and quiescence over all 7{,}333 reachable states) with an explicit-state checker and, on a transliteration of the same model, with the TLC model checker (\cref{sec:formal}). The money properties (at most one capture, only for a provider-recorded execution, only from a frozen decision) hold in every configuration we examined; the completeness properties (every started execution is charged, every job settles) hold under five stated assumptions, and removing each load-bearing one yields a concrete counterexample.
\item Two latent gaps that 600 unit tests had not caught: an implicit \emph{bounded-stall} assumption on the API handler's single launch call, for which we verify a few-line mitigation that narrows the assumption rather than removing it, and a \emph{non-composability} between the release auditor's per-phase deadlines and the ledger reservation lifetime, quantified (up to 7{,}650\,s) with a satisfiability-modulo-theories (SMT) solver that also checks the billing arithmetic as written.
\item Measurements of the protocol on the production service, joined with the provider's own execution and task records (\cref{sec:eval}): settlement adds about 0.35\,s of control-plane work to the read that performs it and completes 4.8\,s after provider completion with the SDK's polling, or about a minute and a half on the scheduled path. The join also exposes a third gap, in the \emph{metering}: the anchor \dyson{} copies from the provider is the time the task was \emph{scheduled}, not the time its container started, so an account is billed for the provider's own 60--88\,s of provisioning---85--91\% of a short job's billed seconds and 33--67\% of its credits above the one-minute minimum---and a job cancelled before any container ran is still charged the minimum. The fix changes one field in the observation step, on which no invariant depends, and adds one provider read. No customer job ran during the study; the finding is a property of the code, established on our own jobs.
\item From fourteen days of production logs, the observation that a one-minute Cloud~Run schedule delivers a useful reconciler run every 83\,s at the median, in overlapping pairs 40\% of the time, because the provider's start delay exceeds and varies by as much as the period; a simulator calibrated on these measurements places the single-lease scheduler's settlement capacity at about ten jobs per minute on the measured cadence against twenty on the nominal one.
\item Design rules for anyone building a metered job service on an at-least-once cloud primitive (\cref{sec:discussion}). The artefact---checkers, SMT scripts, simulator, harness and raw records---regenerates every number in \cref{sec:formal,sec:eval}.
\end{enumerate}

\section{Background and Motivation}
\label{sec:background}

\subsection{The execution primitive: Cloud Run Jobs}
\label{sec:cloudrun}

\dyson{} runs every workload as one \emph{execution} of a pre-created Cloud~Run~Job with \code{taskCount=1}, \code{parallelism=1} and \code{maxRetries=0}. The provider exposes, per execution, a \code{createTime}, a \code{startTime}, a \code{completionTime}, and three one-task counters \code{succeededCount}, \code{failedCount}, \code{cancelledCount}; the implementation reads \code{startTime} as the moment the task's container started and treats its absence as ``no task ever started''. The execution's single task is a separate resource with its own \code{scheduledTime}, \code{startTime} and \code{completionTime}, which the implementation does not read. \Cref{sec:eval-metering} shows that the two \code{startTime}s differ: the execution's is stamped when the task is scheduled, the task's when its container starts. Three provider properties shape the design. First, the provider bills jobs ``for the entire lifetime of any instance started, with a minimum of 1 minute'', rounded up to 100\,ms~\cite{gcp2026runpricing}; \dyson{}'s own one-minute minimum (a product decision recorded in \code{billing.py}, not attributed there to the provider) coincides with it. Second, GPU tasks are capped at one hour~\cite{gcp2026tasktimeout} and an L4 instance requires at least 4~vCPU and 16~GiB~\cite{gcp2026runjobsgpu}, so the GPU profile exposes a 3{,}300\,s user-code maximum and reserves 300\,s for startup, result publication and clean exit. Third---the property that drives most of the protocol---the execution record is \emph{eventually} consistent in a specific way: a terminal counter can become visible before \code{completionTime}, the \code{:run} call can create an execution whose response is lost, and a freshly created execution may not yet appear in the executions list; the implementation's comments record these observations (``counters alone cannot authorize billing''; ``Cloud Run could not prove one exact execution or exhaustive absence''). We treat the provider as a \emph{trusted but eventually consistent metering oracle}: its timestamps are authoritative once complete and mutually ordered, but their visibility is delayed and partial.

\subsection{The money authority: the CrossGL Ledger}
\label{sec:ledger}

Credits live in a separate FastAPI/PostgreSQL service, the Ledger, which is the ``sole billing owner'' for all CrossGL products. It exposes an internal escrow API: \emph{reserve} a hold for an amount with a time-to-live between 60 and 86{,}400\,s, \emph{capture} up to the reserved amount, or \emph{cancel}; stale holds expire. Holds are of two kinds, consumed in a fixed order---\emph{included} monthly allowance first (status \code{quota\_reserved}), then \emph{paid} shared balance (\code{reserved}). Every call carries an idempotency key; a replay with the same key and the same request fingerprint returns the existing \emph{live} hold (a cancelled or expired hold is not matched, so a replay then mints a new one), and a replay with a different fingerprint is refused with HTTP~409. Capture is idempotent on an already-captured hold and otherwise permitted only from a live reserved state; cancel is idempotent on cancelled or expired holds and otherwise returns 409. The Ledger is thus an escrow manager in the sense of O'Neil~\cite{oneil1986escrow}: it holds, releases or settles a bounded amount knowing nothing about compute; everything that makes the \emph{compute} side correct is \dyson{}'s responsibility.

\subsection{The legacy design and why it failed}
\label{sec:legacy}

\dyson{}'s repository (237 commits across all branches) records a first design that is instructive because it is the one most teams would build first. From October~2024 to June~2025 the SDK tokenised the user's function; asked hosted language models to choose the hardware (first a plurality vote of identical one-token calls, later a two-tier ensemble of seven \emph{voter} endpoints and a \emph{judge} model choosing among six GPU and CPU targets with deterministic fallbacks); asked a controller to start a long-lived \emph{shared} Compute~Engine VM for that target; POSTed the \code{dill}-serialised function to the VM's fixed public IP over plain HTTP and polled for the result; and, \emph{after the result arrived}, computed \code{time\_taken = end - start} on the client, including the up-to-60\,s VM boot wait and the polling, and called \code{deduct\_credits} with a hard-coded price table and no idempotency key that we could find. The server never metered anything. \Cref{sec:formal-legacy} formalises this design in twenty states and exhibits three violations: a client that crashes, loses connectivity or declines to call \code{deduct\_credits} consumes compute that is never billed; a client that retries a deduction whose response was lost is charged twice; and the billed duration is a client-side wall clock rather than the provider's record. These are properties of \emph{where} the design metered, not of how it routed; the repository contains no evaluation of the router against a cost oracle, and the GA release removed both together, its architecture document giving as the rationale for the redesign ``an immutable tenant/job identity, a fixed resource profile, a hard timeout, private artifacts, trusted runtime metering, and an idempotent Ledger settlement record.''

\subsection{Requirements}
\label{sec:requirements}

From the legacy failures and the provider properties we derive the requirements that the GA protocol must meet and that \cref{sec:formal} checks:

\begin{description}[leftmargin=1.2em,itemsep=1pt,font=\normalfont\itshape]
\item[R1 Provider-authoritative metering.] A charge may be derived only from complete, ordered provider timing (\code{createTime}~$\le$~\code{startTime}~$\le$~\code{completionTime}) of an execution bound to the job.
\item[R2 Exactly-once settlement.] A job is charged at most once, never for more than its pre-announced ceiling, and the decision that moved money is immutable and replayable.
\item[R3 No unbilled result-producing compute.] A hold is never released while an execution bound to the job can still produce a result, or after it has produced a timely one.
\item[R4 Exactly one launch.] At most one provider execution is ever requested for a job, and replays of the submission recover that execution rather than creating another.
\item[R5 Bounded capacity accounting.] Per-account concurrency counters and active-job pointers never leak, under every interleaving of crashes.
\item[R6 Fail-closed identity.] Any drift between a job's embedded identities and its storage path, provider resources or hold is an incident that stops the lifecycle rather than a condition to repair silently.
\end{description}

Requirements R1--R6 are stated for a single job. They are deliberately silent on routing quality, which \cref{sec:design-routing} treats as a separate, weaker concern.

\section{The \dyson{} Protocol}
\label{sec:design}

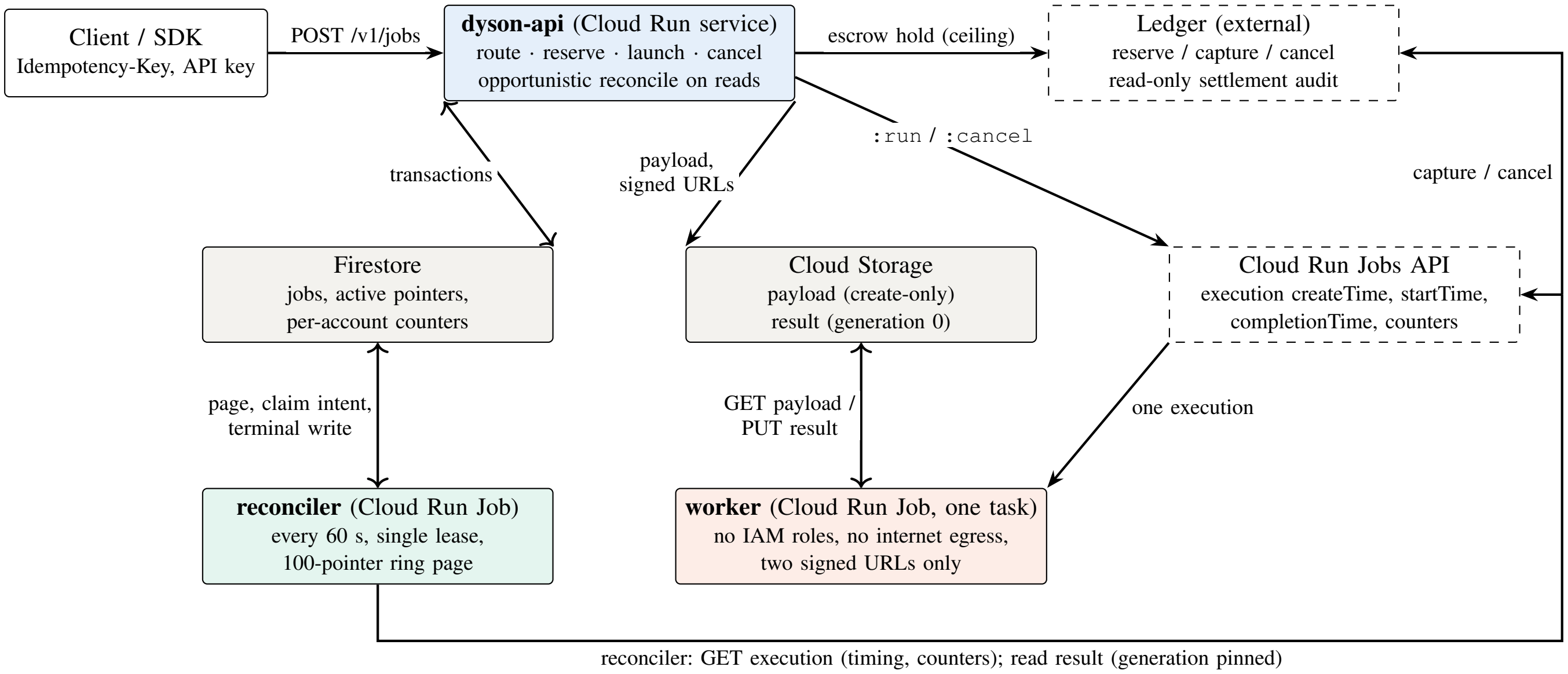
\begin{figure*}[t]
\centering
\begin{tikzpicture}[font=\footnotesize, x=0.92mm, y=0.92mm,
  box/.style={draw, rounded corners=1.5pt, minimum height=10mm, minimum width=40mm, inner sep=3pt, align=center},
  store/.style={box, fill=dpale},
  ext/.style={box, dashed},
  arr/.style={-{Stealth[length=2mm]}, thick},
  lbl/.style={font=\scriptsize, inner sep=1.5pt, fill=white, align=center}]
\node[box, minimum width=30mm] (client) at (0,0) {Client / SDK\\\scriptsize Idempotency-Key, API key};
\node[box, fill=dblue!12] (api) at (60,0) {\textbf{dyson-api} (Cloud Run service)\\\scriptsize route $\cdot$ reserve $\cdot$ launch $\cdot$ cancel\\\scriptsize opportunistic reconcile on reads};
\node[ext] (ledger) at (135,0) {Ledger (external)\\\scriptsize reserve / capture / cancel\\\scriptsize read-only settlement audit};
\node[store] (fs) at (30,-30) {Firestore\\\scriptsize jobs, active pointers,\\\scriptsize per-account counters};
\node[store] (gcs) at (90,-30) {Cloud Storage\\\scriptsize payload (create-only)\\\scriptsize result (generation 0)};
\node[ext] (cr) at (150,-30) {Cloud Run Jobs API\\\scriptsize execution createTime, startTime,\\\scriptsize completionTime, counters};
\node[box, fill=daqua!12] (rec) at (30,-60) {\textbf{reconciler} (Cloud Run Job)\\\scriptsize every 60 s, single lease,\\\scriptsize 100-pointer ring page};
\node[box, fill=dorange!12] (worker) at (90,-60) {\textbf{worker} (Cloud Run Job, one task)\\\scriptsize no IAM roles, no internet egress,\\\scriptsize two signed URLs only};
\draw[arr] (client) -- node[lbl,above]{POST /v1/jobs} (api);
\draw[arr] (api) -- node[lbl,above]{escrow hold (ceiling)} (ledger);
\draw[arr,<->] (api.south west) -- node[lbl,left,pos=0.5]{transactions} (fs.north east);
\draw[arr] (api.south east) -- node[lbl,left,pos=0.5]{payload,\\signed URLs} (gcs.north west);
\draw[arr] (api.east) ++(0,-3) -- node[lbl,above,pos=0.42]{\code{:run} / \code{:cancel}} (cr.north west);
\draw[arr] (cr.south west) -- node[lbl,below right,pos=0.35]{one execution} (worker.north east);
\draw[arr,<->] (worker) -- node[lbl,left]{GET payload /\\PUT result} (gcs);
\draw[arr,<->] (rec) -- node[lbl,left]{page, claim intent,\\terminal write} (fs);
\draw[thick] (rec.south) -- (30,-73) -- (177,-73) -- (177,-30);
\draw[arr] (177,-30) -- (cr.east);
\draw[arr] (177,-30) -- (177,0) -- (ledger.east);
\node[lbl,anchor=north] at (100,-73.5) {reconciler: GET execution (timing, counters); read result (generation pinned)};
\node[lbl,anchor=east] at (176.5,-15) {capture / cancel};
\end{tikzpicture}
\caption{\dyson{} release topology. Solid boxes are \dyson{} components and the client that drives them; dashed boxes are external authorities for money (Ledger) and time (Cloud~Run). The worker holds no credentials: it receives only two short-lived signed URLs and runs on a network that reaches Google APIs alone. The reconciler never launches and never signs URLs; it reads provider timing, reads result objects with their generation pinned, and moves money.}
\label{fig:arch}
\end{figure*}

\dyson{} consists of four deployable components per release channel (\cref{fig:arch}): a public control-plane service \code{dyson-api}; four immutable, commit-addressed worker Jobs, one per profile; an immutable reconciler Job driven by a one-minute Cloud~Scheduler schedule; and two data stores, a Firestore database for job metadata and a Cloud~Storage bucket for payloads and results. The Ledger is external. \Cref{tab:profiles} lists the profiles, which are fixed at release time and verified by the deployment pipeline before a revision receives traffic. All sizes, timeouts and rates below are those of release 1.0.1 as deployed on the production channel (commit \code{b3fc91e}, branch \code{release/dyson-ga}, deployed 11~September~2026 and unchanged since), read from the code rather than from documentation. The package differs from the earlier working tree we first analysed (\code{0677b0a}) only in the reconciler's handling of overlapping runs and the classification of its run-level failures (\cref{sec:design-reconcile}); the per-job protocol is byte-identical.

\begin{table}[t]
\centering\footnotesize
\caption{Execution profiles in release 1.0.1. Rates are in credits per minute with a one-minute minimum once compute starts; the Growth tier multiplies estimate and capture by 0.85.}
\label{tab:profiles}
\setlength{\tabcolsep}{3pt}
\begin{tabular}{@{}lllrr@{}}
\toprule
Profile & Shape & Runtime & Max code & Rate \\
\midrule
\code{cpu-small} & 1 vCPU, 512 MiB & Python/NumPy & 900 s & 0.02 \\
\code{cpu-balanced} & 2 vCPU, 2 GiB & Python/NumPy & 1{,}800 s & 0.05 \\
\code{cpu-highmem} & 4 vCPU, 8 GiB & Python/NumPy & 3{,}600 s & 0.12 \\
\code{gpu-l4} & 4 vCPU, 16 GiB, L4 & PyTorch/CUDA & 3{,}300 s & 0.30 \\
\bottomrule
\end{tabular}
\end{table}

\subsection{Trust boundaries}
\label{sec:design-trust}

The design separates four principals. The \emph{client} is untrusted: it may replay, crash and submit arbitrary Python, and it never gets the chance to report a duration. The \emph{worker} runs that Python as a service account with no project IAM roles, on a VPC whose egress permits only the restricted Google APIs range, with its environment stripped before any network call and the user code in a child process under resource limits; its only capabilities are a signed GET on the payload object and a signed PUT on the result object, both scoped to the job's prefix and expiring after the launch grace plus the task timeout. The \emph{API} and \emph{reconciler} are trusted \dyson{} code: the API can mutate Firestore, sign URLs, run and cancel executions and call the Ledger; the reconciler can do the same except sign URLs or launch; neither can modify the worker Job templates, created once per release and verified. The \emph{provider} and the \emph{Ledger} are external authorities for time and money; \dyson{} stores only canonical, non-secret projections of what they return.

\subsection{Submission: idempotency by construction}
\label{sec:design-submit}

\code{POST /v1/jobs} requires an \code{Idempotency-Key} of 8--128 characters. \dyson{} does not store the key; it derives the job identifier deterministically as $\mathrm{uuid5}(\text{account}, \text{key})$ and a SHA-256 fingerprint of the canonical request body. A replay with the same key and the same fingerprint converges on the same job document; a replay with a different fingerprint is refused with 409 (``used for a different job''). Because the job identifier is a pure function of the account and the key, two concurrent first submissions race on a Firestore \emph{create} of the same document, and exactly one wins.

The submission path then performs, in order: (1) \emph{reserve before launch}---the credit ceiling for the full user timeout is held in the Ledger with idempotency key \code{dyson:\{job\}:\{included|paid\}} and a time-to-live of $\text{timeout} + 6{,}330$\,s (\cref{sec:formal-smt} explains the constant); (2) a single Firestore transaction that creates the job in \code{queued/preparing}, creates the global active pointer \code{dysonActiveJobs/\{job\}} and increments the per-account \code{active\_job\_count}, refusing with 429 if the account's concurrency limit (3 or 10 by plan) is reached; (3) a create-only write of the payload object, whose bytes are compared on replay; (4) a compare-and-set \emph{launch claim} \code{preparing$\to$launch\_requested}, which fails if the 300\,s submission deadline has passed; and (5) exactly one \code{:run} call carrying the job id, a 32-character private \emph{launch identity}, the two signed URLs and the user timeout as environment overrides, with the task timeout set to the user timeout plus a 300\,s controller reserve. Only the invocation that wins the launch claim may call \code{:run}; a replay that finds the job in \code{launch\_requested} without a persisted operation searches for the execution by identity (\cref{sec:design-reconcile}) and never launches again.

Failures on this path are classified by what is \emph{known}. If Firestore's outcome is ambiguous (the commit may have succeeded), the hold is deliberately preserved and the caller receives 503; a later exact replay will find the document or prove its absence. If a definitive pre-launch failure occurs, a \emph{preparation-failure claim} is taken on the same \code{preparing} precondition as the launch claim---so the two are mutually exclusive---and the hold is cancelled only once that claim is durable (idempotently, so a replay that observes the claim may repeat the cancellation). A job whose submitter never returns is reclaimed by the reconciler after the submission deadline through a third claim, \code{preparation\_expired}, on the same precondition.

\subsection{Routing: the smallest compatible shape}
\label{sec:design-routing}

Routing is intentionally conservative. \code{POST /v1/estimate} and the submission path share one function, \code{route\_profile}, which applies four rules in order: an explicit profile is honoured; a request with \code{requires\_gpu} or \code{workload\_type="inference"} routes to \code{gpu-l4}; a memory hint above 2\,GiB routes to \code{cpu-highmem}; a hint above 0.5\,GiB or parallelism above 1 routes to \code{cpu-balanced}; everything else routes to \code{cpu-small}; a memory hint that exceeds the chosen profile, or a GPU request with an explicit CPU profile, is refused with 422 rather than routed. The response carries the chosen profile, the clamped timeout and \code{maximum\_credits}, the ceiling the Ledger will hold. The policy is a monotone function of declared requirements and makes no attempt to predict runtime; its only correctness obligation is that the chosen shape is \emph{compatible} and that the ceiling announced before launch is the ceiling held (\cref{sec:discussion}).

\subsection{The job lifecycle}
\label{sec:design-lifecycle}

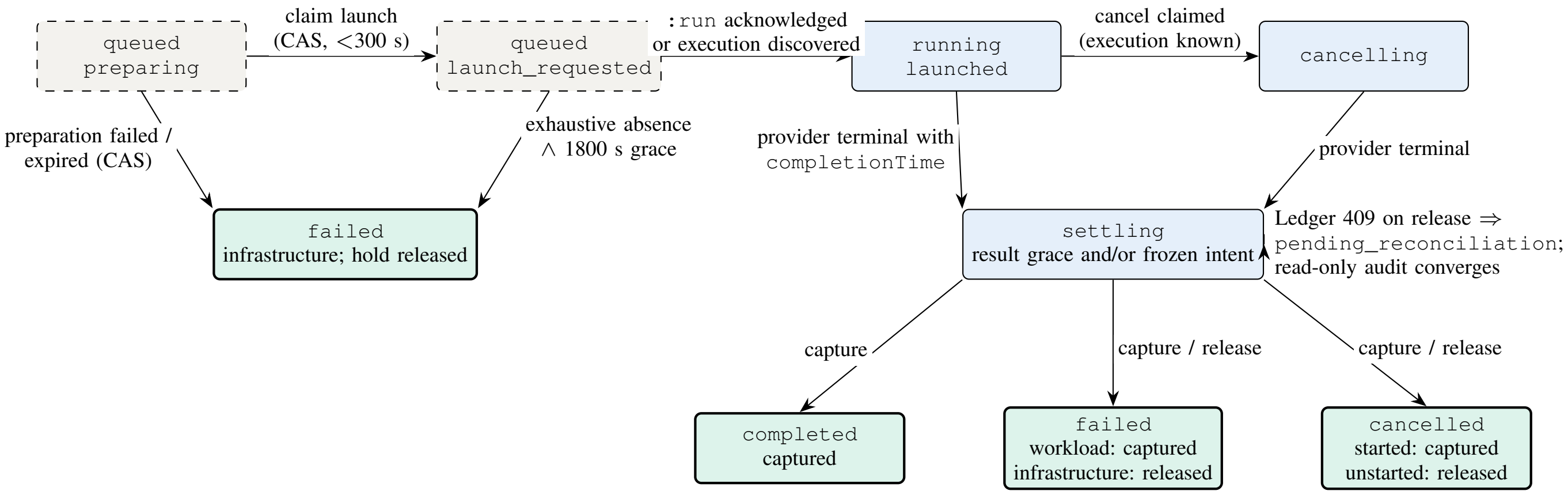
\begin{figure*}[t]
\centering
\begin{tikzpicture}[font=\scriptsize, x=0.9mm, y=0.9mm, >={Stealth[length=1.8mm]},
  st/.style={draw, rounded corners=2pt, minimum height=8mm, minimum width=24mm, inner sep=3pt, align=center},
  pub/.style={st, fill=dblue!12},
  priv/.style={st, fill=dpale, dashed},
  term/.style={st, fill=daqua!15, thick},
  lab/.style={font=\scriptsize, align=center, inner sep=1.5pt, fill=white}]
\node[priv] (prep) at (0,34) {\code{queued}\\\code{preparing}};
\node[priv] (lr) at (52,34) {\code{queued}\\\code{launch\_requested}};
\node[pub] (run) at (104,34) {\code{running}\\\code{launched}};
\node[pub] (canc) at (156,34) {\code{cancelling}};
\node[pub, minimum width=34mm] (settle) at (124,10) {\code{settling}\\\scriptsize result grace and/or frozen intent};
\node[term] (failedpre) at (26,10) {\code{failed}\\\scriptsize infrastructure; hold released};
\node[term] (completed) at (84,-16) {\code{completed}\\\scriptsize captured};
\node[term] (failed) at (124,-16) {\code{failed}\\\scriptsize workload: captured\\\scriptsize infrastructure: released};
\node[term] (cancelled) at (164,-16) {\code{cancelled}\\\scriptsize started: captured\\\scriptsize unstarted: released};
\draw[->] (prep) -- node[lab,above]{claim launch\\(CAS, $<$300 s)} (lr);
\draw[->] (lr) -- node[lab,above]{\code{:run} acknowledged\\or execution discovered} (run);
\draw[->] (run) -- node[lab,above]{cancel claimed\\(execution known)} (canc);
\draw[->] (prep.south) -- node[lab,left,pos=0.5]{preparation failed /\\expired (CAS)} (failedpre.north west);
\draw[->] (lr.south) -- node[lab,right,pos=0.4]{exhaustive absence\\$\wedge$ 1800 s grace} (failedpre.north east);
\draw[->] (run.south) -- node[lab,left,pos=0.5]{provider terminal with\\\code{completionTime}} (settle.north west);
\draw[->] (canc.south) -- node[lab,right,pos=0.5]{provider terminal} (settle.north east);
\draw[->] (settle.south west) -- node[lab,left,pos=0.55]{capture} (completed.north);
\draw[->] (settle.south) -- node[lab,right,pos=0.55]{capture / release} (failed.north);
\draw[->] (settle.south east) -- node[lab,right,pos=0.55]{capture / release} (cancelled.north);
\draw[->] (settle.east) to[out=30,in=-30,looseness=5] (settle.east);
\node[lab, anchor=west, align=left] at (144,10) {Ledger 409 on release $\Rightarrow$\\\code{pending\_reconciliation};\\read-only audit converges};
\end{tikzpicture}
\caption{Job lifecycle. Public statuses are \code{queued}, \code{running}, \code{cancelling}, \code{settling} (active; a global pointer and a per-account counter slot exist) and \code{completed}, \code{failed}, \code{cancelled} (terminal; no pointer). The private \code{submission\_stage} refines \code{queued}. Every arrow is one Firestore transaction with a compare-and-set precondition; billing outcomes are annotated on terminal states.}
\label{fig:lifecycle}
\end{figure*}

\Cref{fig:lifecycle} shows the lifecycle. Four public statuses are \emph{active}---\code{queued}, \code{running}, \code{cancelling}, \code{settling}---and are the only statuses for which a global pointer and a per-account counter slot may exist; three are terminal. A private \code{submission\_stage} refines \code{queued} into \code{preparing}, \code{launch\_requested}, \code{preparation\_expired} and \code{preparation\_failed}. Each transition is a Firestore transaction whose precondition is the exact source state; one that finds a different state returns the current document and never overwrites a concurrent writer (``never regress a concurrent terminal commit''). Every transaction and every read first validates that the document's embedded account and job identities match its path, that its persisted Cloud~Run resources match the release's namespace, that its submission deadline equals creation time plus exactly 300\,s, and that an active document has exactly one pointer while a terminal one has none; any failure raises a typed \emph{integrity incident}, the API answers 503, and nothing is repaired (R6).

The transition into a terminal state deletes the pointer and decrements the counter in the same transaction that writes the terminal projection; the only other transaction that touches them is the reconciler's repair of an exact orphan pointer (\cref{sec:design-reconcile}). It refuses to decrement below one while a pointer exists (an \emph{underflow} incident) and refuses a terminal projection that does not agree field-by-field with the frozen settlement intent.

\subsection{Settlement: freeze the decision, then move the money}
\label{sec:design-settle}

The heart of the protocol is how an active job becomes terminal with the right amount captured. Settlement is driven by \code{reconcile\_job}, a single function invoked both by the scheduled reconciler and \emph{opportunistically} by the API on every authenticated read of an active job (\code{GET}, \code{/result}, \code{/cancel}), the latter under a 20\,s deadline owned by the request. The function is idempotent and re-derives everything from durable state; it can be interrupted at any point.

\paragraph{Discovering the execution} If the job has a persisted operation but no execution name, the operation is read and the execution name is taken from its metadata (available even while the operation is still running). If neither is known, the reconciler lists the worker Job's executions in pages of 100 with at most ten pages per pass, accepting a candidate only if its environment carries exactly the job id, the private launch identity and the user timeout, its template timeout equals the persisted task timeout, and its \code{createTime} is not more than 5\,s before the durable launch claim. Multiple matches, a conflicting identity, a malformed or repeated page token or an exhausted bound raise \code{ExecutionLookupIncompleteError}, which keeps the hold. Only an \emph{exhausted} list returns ``absent'', and absence releases the hold only if the operation is not still running and at least 1{,}800\,s have passed since the launch claim---the \emph{exhaustive-absence} rule.

\paragraph{Reading the provider} Once an execution is known, its record is read and matched against the same identity predicate. The execution is treated as terminal only when \code{completionTime} is present \emph{and} exactly one of the three counters equals one; a counter without a completion timestamp means ``keep polling'', while a counter outside $\{0,1\}$ or several counters set is treated as a lookup failure that keeps the hold and marks the job \code{pending\_reconciliation}. For a terminal execution the duration is $\max(0.1, \code{completionTime} - \code{startTime})$ with all three timestamps required to be finite, positive and ordered; the one exception is a cancelled execution with no \code{startTime}, which the implementation reads as proof that no task ever ran (R1)---a reading \cref{sec:eval-metering} corrects: the field marks scheduling, not the container.

\paragraph{Reading the result} The worker publishes a single JSON envelope with a \code{PUT} that requires generation~0, so a duplicate task or a late retry can never overwrite the first object. The envelope must have exactly the success key or exactly the failure key set, a bounded payload, the job id, and the private launch identity; its generation and SHA-256 are recorded at settlement and every later read of it is pinned to that generation. Its success bit must agree with the provider: the worker exits zero only after publishing \code{ok=true} and raises after publishing \code{ok=false}, so a succeeded execution with a failure envelope (or vice versa) is a contradiction and the envelope is discarded. If a started execution is terminal but no valid envelope is present, the reconciler begins a 120\,s \emph{result-publication grace}, persisting the observed terminal state, completion time and duration; an envelope that appears later is accepted only if the provider's object-creation time precedes the grace expiry, and a change in the persisted terminal facts during the grace is an error.

\begin{table}[t]
\centering\footnotesize
\caption{The five admissible settlement decisions. ``Started'' means the execution record carries a start time; ``timely result'' means a valid envelope whose creation time is within the publication grace and whose success bit agrees with the provider counter.}
\label{tab:decisions}
\setlength{\tabcolsep}{3.5pt}
\begin{tabular}{@{}lllll@{}}
\toprule
Provider state & Started & Timely result & Final status & Billing \\
\midrule
succeeded & yes & \code{ok=true} & completed & capture \\
failed & yes & \code{ok=false} & failed, workload & capture \\
succeeded/failed & yes & none & failed, infrastructure & release \\
cancelled & yes & any & cancelled & capture \\
cancelled & no & --- & cancelled, 0 s & release \\
\bottomrule
\end{tabular}
\end{table}

\paragraph{Freezing the intent} From these facts the reconciler forms one of exactly five decisions (\cref{tab:decisions}) and persists it as an immutable \emph{settlement intent}: a 17-key record containing the execution name and state, whether and when it started, when it completed, the profile, the derived duration, the billing action, the final status and failure type, and the result's availability, digest, generation and creation time. The transaction that writes the intent moves the job to \code{settling}, refuses if an intent already exists, refuses a resultless intent before the grace has expired, and refuses an intent whose start facts disagree with any already persisted while the job was running (``replay cannot replace durable Cloud~Run timing''). The intent is validated by a dependency-free predicate that admits only the five shapes and re-derives the duration arithmetic; the same predicate is applied on creation, on every later read, and by the release auditor.

\paragraph{Moving the money} Only with a frozen intent does \dyson{} call the Ledger. A \emph{capture} charges $\min(\text{metered}, \text{ceiling})$, where metered is $\text{rate} \times \max(1, \text{duration}/60) \times \text{multiplier}$, allocated greedily across the included and paid holds in stored order; a \emph{release} cancels the holds with the reason \code{cancelled\_before\_start} or \code{infrastructure\_failure} (pre-execution releases carry their own four reasons). Both are idempotent at the Ledger, so a reconciler that dies between the Ledger call and the terminal write simply repeats the frozen action on its next pass. A release that the Ledger refuses with 409 (a non-cancellable hold; an \emph{expired} hold cancels with 200) is not treated as cancellation: the job stays active in \code{pending\_reconciliation} with an aging conflict record, and a \emph{read-only} settlement audit against the Ledger's reservation history converges it to \code{cancelled} or, only when performed by the scheduled reconciler, to a terminal \code{conflicted} state that preserves the Ledger's captured totals and raises an alert; within the protocol the branch is defensive, since a frozen capture intent is never followed by a release (\cref{sec:formal-model}). To the customer a parked job still reads as active and its result endpoint answers 409 until the job is terminal; a human resolves a \code{conflicted} job's money. The terminal write happens last, in the same transaction that removes the pointer and the counter slot.

\subsection{Cancellation}
\label{sec:design-cancel}

A user cancel is itself a durable intent: \code{POST /cancel} commits \code{running$\to$cancelling} with the exact execution name and a request timestamp \emph{before} calling Cloud~Run, and is refused with 409 while the job is still being scheduled (no execution name yet) or already settling. The provider call is re-dispatched on each reconciliation pass, at most once every 15\,s, until the execution is terminal. Whether the cancellation is billed is decided by the provider's record, not by the request: an execution with no \code{startTime} releases the hold at zero duration, while one with a \code{startTime} is metered with the one-minute minimum (\cref{tab:decisions}); because the execution's \code{startTime} is stamped at scheduling, the first branch is rarely reached (\cref{sec:eval-settlement}).

\subsection{The scheduled reconciler}
\label{sec:design-reconcile}

The reconciler is a Cloud~Run~Job started every minute with a 60\,s task timeout. It acquires a single lease (75\,s) on a control document, takes one page of up to 100 active pointers starting at a durable cursor in document-id order (wrapping once at the end of the ring), and runs \code{reconcile\_job} on each pointer's target within a 45\,s runtime budget, of which the last 5\,s are kept back to commit the cursor over the prefix of the page that was fully processed; each provider call is capped at 20\,s. Pointer trust is strict: a malformed pointer abandons the page without cursor progress, a pointer whose job is authoritatively absent is the one case of \emph{orphan repair} (pointer deleted, counter decremented, underflow-protected), and a pointer whose job is terminal or lineage-invalid is an incident. Because the provider starts a scheduled execution tens of seconds after the schedule fires (\cref{sec:eval-logs}), two executions regularly overlap; the deployed revision treats a lease younger than 60\,s (the 75\,s lease less a 15\,s tail) as a \emph{healthy overlap}, which the late run observes without a write, while an older lease counts as contention, and a second consecutive contention or a zero-progress deadline is an application failure, logged as one structured event of a closed set of kinds before the process exits successfully, so that the provider's task retry (\code{maxRetries}~1), which would replay the cursor page, is confined to failures before the entry point runs. The same control document carries a source-bound \emph{completeness cycle}: proof that a full traversal of the ring has verified every pointer against the conflict index since the current release was deployed. Opportunistic reconciliation on API reads shares the same code but may not finalise a \code{conflicted} outcome; it merely accelerates the common path.

\subsection{Release engineering as part of the protocol}
\label{sec:design-release}

Much of what makes the protocol trustworthy lives outside the request path. A release deploys digest-pinned images and commit-addressed Jobs with a paused schedule, deploys the API at zero traffic, verifies the candidate's topology and only then shifts traffic and resumes the schedule. Approval requires two further, manually run gates: an acceptance runner submits four probe jobs (success, workload failure, an induced infrastructure failure with no envelope, and a cancellation) on \code{cpu-small} and reads every Ledger reservation before any terminal \dyson{} read, proving captures and zero-charge releases independently; and a read-only auditor (hard cap 500{,}004 document reads, no mutation methods) scans all jobs, pointers and counters at one Firestore snapshot and must return \code{clear}: identities bind to paths, every active job has exactly one pointer and vice versa, counters equal active-job counts, every intent and terminal projection re-validates, every retention-eligible result is still readable, and every active row is within its phase deadline. We mention these gates because \cref{sec:formal} finds that the auditor's deadline rules and the reservation lifetime are not mutually consistent.

\section{Formal Analysis}
\label{sec:formal}

The implementation enforces its invariants with an 11.5\,kLOC package of which roughly half is hand-written validation code, plus some 1{,}800 lines of prose specification. That is evidence of care, not of correctness: the invariants are only as good as the interleavings the implementers imagined. We therefore extracted the protocol of \cref{sec:design} into an explicit-state model and checked it exhaustively. The model is small by design---one job, finitely many actors---because the properties of interest (R1--R6) are all \emph{per-job} properties whose violations arise from interleavings of crashes and provider delays, not from scale.\footnote{The checker is under 500 lines of Python with no external dependencies and explores all configurations in a few seconds. We chose a bespoke checker so that every transition could be mapped to the implementation function it abstracts (the artefact's \code{TRANSITION\_MAP.md}); the artefact also contains a TLA$^+$ transliteration of the same model, checked with TLC, which we use to cross-validate the Python results (\cref{sec:formal-results}).}

\subsection{Model}
\label{sec:formal-model}

\paragraph{State} The state (tabulated against the implementation fields in \cref{app:state}) records the durable job document (status, submission stage, persisted operation/execution knowledge, cancellation marks, result-grace marks, the frozen intent and its two decisive bits, billing status), the active pointer and the per-account counter, the payload object, the Ledger hold (one of \emph{none}, \emph{reserved}, \emph{captured}, \emph{cancelled} or, in one counterfactual, \emph{expired}, with saturating counters of holds created and captures applied), the provider's view of the execution (\emph{none}, \emph{created}, \emph{started}, \emph{done} with outcome; whether \code{startTime} exists; whether \code{completionTime} has become visible; whether the execution appears in the list), the result object (absent, \code{ok} or \code{fail}, and whether its creation time falls after the publication-grace expiry), a one-bit program counter for the API handler (\emph{idle} or \emph{launch claimed}), and three monotone clocks (submission deadline passed, launch grace elapsed, result grace expired).

\paragraph{Transitions} Each transition is one durable step of the real system: a Firestore transaction, a Ledger call, a Cloud~Run call, a provider state change, a worker action, or a clock tick. There are 48 labelled transitions grouped by actor: the API submission path (reserve, create, write payload, claim preparation failure, claim launch, the single \code{:run} with three outcomes---created and persisted, created but response lost, refused---and crash), the environment (three clocks and, in one counterfactual, hold expiry), Cloud~Run (listing, start, finish, cancel before or after start, completion becoming visible), the worker (publish \code{ok} or \code{fail} while running; a result object that materialises only after the provider has recorded the execution as finished, which is what an in-flight PUT of a killed or cancelled worker looks like; crash without publishing), the user (cancel claim, cancel dispatch) and the reconciler (every branch of \code{reconcile\_job}: pre-execution cleanup, execution discovery, exhaustive-absence release, running observation, cancel re-dispatch, the four intent-claim transitions that cover the five decisions of \cref{tab:decisions}, result-grace begin, Ledger capture or cancel, the two 409 conflict paths, and the terminal write). Forty-three of the 48 fire in the baseline; four are enabled only by a counterfactual switch, and one---a release attempted against a captured hold---is unreachable in every configuration because a frozen capture intent is never followed by a release intent (the implementation keeps the branch defensively). The abstraction is exact for the API, whose every step is one Firestore transaction or one external call, and for the reconciler's money movement and terminal write; it is coarser for the reconciler's \emph{observation} step, which in the code is a Cloud~Run read, a result read and then the intent-claim transaction, and in the model is one transition. We collapse it because the claim transaction re-validates the job's status and existing intent under Firestore's serialisable isolation, so a stale observation is rejected rather than acted upon; a race between the scheduled and the opportunistic reconciler on the same job is therefore a race between two claim transactions, which the model does represent. Crashes need no explicit modelling beyond the API's one-bit program counter: because every step is a separate transition and the scheduler is free to never schedule a process again, ``a process stops between any two steps'' is simply an interleaving. A ``lost response'' is the interleaving in which the Ledger or provider step occurs and the following Firestore step does not.

\paragraph{Assumptions} Five environment assumptions are explicit switches:
\begin{description}[leftmargin=1.2em,itemsep=1pt,font=\normalfont\itshape]
\item[A1 List completeness.] An execution that exists appears in the provider's executions list before the launch grace elapses.
\item[A2 Eventual completion.] A terminal counter may be visible before \code{completionTime}; eventually both are.
\item[A3 Late results.] A result object may become visible after the provider has recorded the execution as finished, even after the result-publication grace has expired.
\item[A4 Ledger idempotency.] A replayed reservation with the same key returns the same live hold.
\item[A5 Bounded stall.] The API handler that wins the launch claim issues its single \code{:run} call before the 1{,}800\,s launch grace elapses.
\end{description}
A1 and A4 are provider and Ledger properties the implementation relies on explicitly; A2 and A3 are adversarial environment behaviours that are \emph{on} in the baseline and that the implementation must tolerate. A5 is not written anywhere in the code or documentation; we return to it in \cref{sec:formal-findings}. Three things the model deliberately does not represent are stated here so that the results are read at the right strength: the Ledger hold's time-to-live, which we add only as a counterfactual (\cref{sec:formal-results}); the \emph{value} of the provider's timestamps---the model quantifies over the existence of one provider-authoritative duration, not over which provider field supplies it, which is why Finding~\ref{find:anchor} lies outside its reach; and any lag in the visibility of \code{startTime} itself, which the model takes to be visible no later than \code{completionTime} (the join of \cref{sec:eval-metering} finds it stamped at scheduling, a minute before the container starts, so the zero-duration release branch that depends on its absence is safe in practice). The model holds one job, so the per-account counter of \inv{I7} is checked for one job's lifecycle; races between two jobs on the same counter, and the orphan repair of \cref{sec:design-reconcile}, are outside it. R6 (fail-closed identity) is enforced by validation code on every read and write; it is not a reachability property and the model does not check it.

\begin{table}[t]
\centering\footnotesize
\caption{Invariants checked on every reachable state. $H$ is the Ledger hold, $E$ the provider execution, $R$ the result object. ``Timely'' is defined in \cref{tab:decisions}.}
\label{tab:invariants}
\setlength{\tabcolsep}{3pt}
\begin{tabular}{@{}p{0.9cm}p{6.2cm}c@{}}
\toprule
Id & Statement & Req. \\
\midrule
\inv{I1} & $H=\mathit{captured} \Rightarrow E$ is done, its completion is visible and it started & R1 \\
\inv{I2} & at most one capture is ever applied and never two live holds & R2 \\
\inv{I3} & $H=\mathit{captured} \Rightarrow$ a frozen intent with action \emph{capture} exists & R2 \\
\inv{I4} & $H=\mathit{cancelled} \wedge E$ started $\wedge$ timely $R$ $\Rightarrow$ false & R3 \\
\inv{I5} & $H=\mathit{cancelled} \Rightarrow E \notin \{\mathit{created},\mathit{started}\}$ & R3 \\
\inv{I5b} & $H=\mathit{cancelled} \wedge E$ started, not cancelled $\Rightarrow$ grace expired & R3 \\
\inv{I6} & at most one \code{:run} request and one execution ever exist & R4 \\
\inv{I7} & active $\Leftrightarrow$ pointer present $\wedge$ counter $=1$; terminal or absent $\Rightarrow$ no pointer $\wedge$ counter $=0$ & R5 \\
\inv{I8} & terminal $\Rightarrow H \in \{\mathit{captured},\mathit{cancelled}\}$ and the billing status agrees & R2 \\
\inv{I9} & release without any execution $\Rightarrow$ launch grace elapsed & R3 \\
\midrule
\multicolumn{3}{@{}p{8.4cm}@{}}{\emph{Transition-level:} a persisted intent never changes (immutability).} \\
\multicolumn{3}{@{}p{8.4cm}@{}}{\emph{Liveness:} every reachable state can reach a settled state (no stuck states).} \\
\multicolumn{3}{@{}p{8.4cm}@{}}{\emph{Quiescence:} in a settled terminal state only environment steps remain enabled.} \\
\bottomrule
\end{tabular}
\end{table}

\paragraph{Properties} \Cref{tab:invariants} lists the nine invariant families (\inv{I5} has two members), each checked on every reachable state, plus intent immutability (checked on every transition), liveness and quiescence. Liveness is checked structurally: we compute the set of states from which a \emph{settled} state (terminal job with the hold captured or cancelled, or no job and no live hold) is reachable and require it to be the whole reachable set. This is a possibility property---no interleaving of crashes and provider delays leaves the job in a state from which no sequence of retries can finish---and it becomes an eventuality property under the fairness assumption that clocks advance, the provider converges, every execution terminates (the task timeout, which the model carries as a possibility rather than a clock) and some reconciler keeps running. The TLA$^+$ check uses that stronger form ($\Box\Diamond\mathit{Settled}$ under weak fairness of the whole next-state relation); the two agree on every configuration because the reachable graph is acyclic apart from self-loops and one pre-job cycle (reserve, cancel the hold on a failed create, reserve again) that itself contains a settled state, so every fair run reaches a settled state exactly when one is reachable. \inv{I3} and \inv{I9} hold almost by construction of the transitions and are kept because they pin the intent and the launch grace to the places where a refactoring would most plausibly break them.

\subsection{Results}
\label{sec:formal-results}

\begin{table*}[t]
\centering\footnotesize
\caption{Exhaustive exploration results (Python checker; TLC agrees on every distinct-state count in the rows it explores to completion). The first row is release 1.0.1 under assumptions A1--A5; the next three remove benign assumptions; the following five remove one load-bearing assumption each or add one counterfactual environment behaviour; the last three evaluate mitigations for the zombie-handler case. ``Stuck'' states are those from which no settled state is reachable; in the hold-expiry row they are the states from which a refused capture can no longer be avoided, including those in which the job is already parked in pending reconciliation.}
\label{tab:results}
\setlength{\tabcolsep}{4pt}
\begin{tabular}{@{}llrrrl@{}}
\toprule
Configuration & Switches & States & Transitions & Stuck & Violated \\
\midrule
\dyson{} 1.0.1 as implemented & A1--A5 & 7{,}333 & 19{,}751 & 0 & none \\
\quad without eventual completion & $\neg$A2 & 6{,}617 & 17{,}013 & 0 & none \\
\quad without late results & $\neg$A3 & 6{,}053 & 16{,}023 & 0 & none \\
\quad without user cancellation & --- & 2{,}113 & 5{,}309 & 0 & none \\
\midrule
Executions list may be incomplete after grace & $\neg$A1 & 9{,}769 & 28{,}201 & 496 & \inv{I4}, \inv{I5}, \inv{I5b} \\
Release on first miss (no launch grace) & --- & 11{,}569 & 32{,}437 & 2{,}480 & \inv{I4}, \inv{I5}, \inv{I5b} \\
Non-idempotent Ledger & $\neg$A4 & 10{,}999 & 29{,}629 & 0 & \inv{I2} \\
Ledger hold may expire before settlement & --- & 12{,}445 & 39{,}999 & 3{,}008 & none (liveness) \\
Zombie API handler (unbounded stall) & $\neg$A5 & 11{,}389 & 31{,}435 & 1{,}488 & \inv{I4}, \inv{I5}, \inv{I5b} \\
\midrule
Zombie handler + delete payload on release (M-A) & $\neg$A5 & 10{,}149 & 27{,}411 & 384 & \inv{I4}, \inv{I5}, \inv{I5b} \\
Zombie handler + deadline re-check before \code{:run} (M-B) & $\neg$A5 & 7{,}345 & 19{,}781 & 0 & none \\
Zombie handler + M-A + M-B & $\neg$A5 & 7{,}345 & 19{,}781 & 0 & none \\
\bottomrule
\end{tabular}
\end{table*}

\Cref{tab:results} summarises the exploration. Under assumptions A1--A5 the protocol as shipped satisfies all nine invariant families on all 7{,}333 reachable states, the frozen intent is never mutated across 19{,}751 transitions, every reachable state can reach settlement, and every settled terminal state is quiescent. Restricting the adversarial behaviours does not change the verdict but does change the space: without A2 (716 fewer states) or A3 (1{,}280 fewer) the protocol loses nothing, so it does not \emph{depend} on the provider publishing completion atomically or on results appearing promptly; it merely tolerates both, and the publication grace is what makes the tolerance of A3 possible, since a result that appears after the provider's completion record but within the grace is accepted and billed. Removing user cancellation shrinks the space to 2{,}113 states, which shows that cancellation accounts for about seventy per cent of the reachable \emph{states}---a measure of how much the feature adds to the encoding rather than of its risk, but a useful datum for anyone deciding whether to offer it.

\paragraph{Cross-validation with TLC} To guard against errors in our own checker we transliterated the model into TLA$^+$ (\code{DysonSettlement.tla}, 34 state variables, the ten switches---A1--A5, user cancellation, release on first miss, hold expiry, M-A and M-B---as \code{CONSTANTS}) and checked every configuration of \cref{tab:results} with TLC~2.19 under the same invariants, the frozen-intent property as an action property ($\Box[\mathit{intent}\neq\text{``''}\Rightarrow \mathit{intent}'=\mathit{intent}]_{\mathit{vars}}$) and liveness as $\Box\Diamond\mathit{Settled}$ under weak fairness of the whole next-state relation. TLC reports exactly the same number of distinct states as the Python checker in every configuration that it explores to completion (the seven rows of \cref{tab:results} without an invariant violation, 2{,}113 to 12{,}445 states), no invariant or temporal violation in the six passing rows, a temporal violation and no invariant violation in the hold-expiry row (TLC's eventual-settlement property fails exactly where the Python checker finds stuck states), and in each of the five failing rows a violation of the same invariant family at the same or a shorter depth, because TLC stops at the first violation in breadth-first order. The cross-validation is of the checker and the transliteration, not an independent model: run with \code{-continue}, TLC reports in each failing row exactly the invariant families the Python checker reports (\inv{I4}, \inv{I5} and \inv{I5b}, or \inv{I2}) and no others, but it does not confirm the stuck counts, and its zombie-handler trace is the seven-step \inv{I5} trace (release, then a late \code{:run} that creates an execution on a cancelled hold), where the Python checker's first-reported trace is the nine-step \inv{I4} trace printed in \cref{app:traces}. Each TLC run completes in under five seconds; the generated counts differ (21{,}040 versus 19{,}751 for the baseline) only because TLC counts successor \emph{generations} rather than distinct transitions.

Each load-bearing assumption, when removed, fails in the expected way with a short concrete trace. Without A1 the reconciler can exhaust a list that does not yet contain a just-created execution whose \code{:run} response was lost, release the hold, and leave a started execution unbilled (\inv{I4}) and live (\inv{I5}). ``Release on first miss''---the policy a simpler implementation might choose---fails identically, with five times as many stuck states, because the hold is released while the \code{:run} response is still in flight. Without A4 a replay after a crash between reservation and job creation opens a second live hold (\inv{I2}); the implementation avoids this precisely because its reservation key is a pure function of the job id. The hold-expiry row models what Finding~\ref{find:ttl} describes: if the Ledger's time-to-live can elapse before settlement, no invariant is violated---the expired hold refuses capture and the job is parked in \code{pending\_reconciliation}---but 3{,}008 states have no path to settlement. The protocol's money properties therefore hold unconditionally (at most one capture is ever applied, and only for a provider-recorded execution, in every configuration including $\neg$A4, where the \inv{I2} violation is a duplicate \emph{live hold}---credit locked twice, never charged twice), while its \emph{completeness}---that every started execution is eventually charged---rests on A1, A4, A5 and on the hold outliving settlement. That is the precise sense in which the metering is exactly-once.

\subsection{Findings}
\label{sec:formal-findings}

\begin{finding}[Bounded-stall assumption]
\label{find:stall}
The exhaustive-absence release is sound only if the API invocation that won the launch claim issues its \code{:run} call within the launch grace. Without A5 the reconciler may, after 1{,}800\,s of provable absence, release the hold and terminate the job as \code{failed/infrastructure}; a stalled handler that then resumes launches a bona fide execution that downloads the (still present) payload, runs user code to completion, and is never billed because its job is already terminal and pointer-less.
\end{finding}

The shortest trace violating \inv{I4} has nine steps (\cref{tab:results}, row ``Zombie API handler''; printed in \cref{app:traces}; \inv{I5} is already violated two steps earlier, as soon as the hold is released with the execution created): the launch grace elapses while the handler is paused between the claim and the \code{:run} call, the call then creates an execution whose response is lost, and the reconciler's exhaustive listing, taken before the new execution appears, releases the hold. The longer ordering described in the finding---release, terminal write, then a late launch---is also reachable in that configuration (four transitions of the model, every one of which lands in a violating state) and is impossible in the baseline and under mitigation M-B. Is a stall of 30 minutes between two adjacent statements plausible? The API runs on Cloud~Run with a 60\,s request timeout and request-based CPU allocation; once a request has timed out the instance's CPU is throttled until another request arrives, so a thread paused mid-handler could resume much later, although an idle instance may also be terminated, which would end the thread. The window is plausible rather than demonstrated, requires a mostly idle instance for half an hour, and would leave no trace in the release evidence, because the orphan execution lives only in Cloud~Run, which the auditor does not scan. The point is not the probability but that the assumption is \emph{implicit}: nothing in the code, the architecture document or the 600 tests states it. Of two mitigations, deleting the payload object in the release transaction (M-A) does not restore the invariants: a late worker that downloaded the payload before the release still runs. Re-checking the launch deadline immediately before \code{:run} and refusing when it has elapsed (M-B) restores every invariant in the model with the handler stall unbounded. In the model M-B's re-check and the \code{:run} call are one transition; in the implementation they are two statements, so M-B does not remove the bounded-stall assumption but shrinks its window from the 1{,}800\,s launch grace to the interval between the re-check and the provider's creation of the execution---a pause between two statements plus one HTTP call, including a server-side completion after a client timeout---which the client's 30\,s timeout bounds in practice and a 60\,s margin on the re-check absorbs (call it A5$'$). A fence the handler cannot outrun---for example a signed-URL or launch-token expiry checked by the worker itself---would remove the assumption altogether at the cost of a worker-side check. We recommend M-B, a few lines of code, and recording A5 in the architecture document; at the time of writing it is proposed, not deployed.

\begin{finding}[Audit deadlines and reservation lifetime do not compose]
\label{find:ttl}
The reservation lifetime is $\text{timeout} + 6{,}330$\,s, derived from the \emph{nominal} path. The release auditor instead enforces \emph{per-phase} deadlines, each of which (after the 300\,s preparation phase) includes a full 3{,}600\,s settlement grace plus a 120\,s recovery allowance. A job that uses each phase's full budget in sequence is never flagged overdue while it is doing so, yet outlives its hold by up to 7{,}650\,s.
\end{finding}

We established this with an SMT solver (\cref{sec:formal-smt}): maximising settlement time minus hold expiry subject to every phase deadline being met yields $+7{,}650$\,s, independent of the timeout. In that scenario a capture is refused by the Ledger, the job remains in \code{pending\_reconciliation}, compute is unbilled, and the audit reports \code{clear} until the ledger-settlement deadline passes---the hold-expiry row of \cref{tab:results}. Reaching the full excess requires three consecutive phases each to exhaust an hour-long settlement grace with every other budget also used in full (two such phases give 4{,}050\,s, one 450\,s; the transcription of the phase budgets is in \cref{app:smt}), so the practical risk is low; but the audit cannot be used as a proof that no live hold has expired. Either the lifetime should be derived from the sum of the phase budgets (about 2.1\,h more, within the Ledger's 24\,h maximum for every profile), or the phase budgets should share one settlement grace, or the hold should be renewed at each phase boundary; we have evaluated none of the three.

\subsection{SMT checks of the billing arithmetic}
\label{sec:formal-smt}

The money arithmetic is small enough to check outright. We transcribed \code{estimate\_credits}, the included-then-paid split, the capture allocation, the reservation lifetime and the phase deadlines into Z3 over the admissible domain (four rates, two multipliers, timeouts in $[10, 3600]$, durations $\ge 0.1$) and asked for counterexamples. All ten properties hold. Several are immediate from the formulas and serve only to pin the transcription (the charge is capped at the reservation, P1; the one-minute minimum, P3; multipliers only discount, P4; the duration is $\max(0.1, \text{completion} - \text{start})$, P9); the substantive ones are that a job within its timeout is charged exactly its metered cost (P2); that included and paid holds sum to the estimate and each capture respects its hold, across the split (P5); that the lifetime never exceeds the Ledger maximum for any profile (P6); and that settlement on the nominal path precedes expiry (P7), with equality attainable because the lifetime is by construction the sum of the nominal path's budgets. The eleventh query is Finding~\ref{find:ttl} (P8). The check is of the arithmetic as written in the code, not of rounding in the Ledger; the scripts take under a second.

\subsection{The legacy design}
\label{sec:formal-legacy}

For contrast we modelled the 2025 client-metered design of \cref{sec:legacy} with the same method: twenty states and 26 transitions suffice, and three invariants fail with minimal traces: \inv{I4} (unbilled compute) in four steps when the client crashes after execution, \inv{I1} in six, since the only duration ever measured is the client's wall clock, and \inv{I2} in seven, because a lost-response deduction is retried without an idempotency key. The violations are definitional for a design in which the client is the only party that measures and pays; the GA protocol's essential move is to make the party that measures (the provider) and the party that pays (the Ledger) different from the party that runs code, and to let the control plane hold only frozen, replayable decisions between them.

\section{Evaluation}
\label{sec:eval}

Settlement safety is not free: it adds control-plane round trips to every job, delays the moment a job's money is settled, and bounds how many jobs a single reconciler can watch. This section quantifies those costs on the production channel and, where production load is too low to answer a question, with a simulator calibrated against production. We ask: (\textbf{Q1}) what the service meters and bills for a job, and how that compares with the compute the user received; (\textbf{Q2}) how long after an execution completes its money is settled, with and without client polling, and how replay and cancellation behave; (\textbf{Q3}) how the scheduled reconciler behaves in production over two weeks; (\textbf{Q4}) where the single-lease reconciler saturates and how sensitive it is to provider latency; (\textbf{Q5}) how \dyson{}'s per-minute prices compare with the provider's list prices for the same shapes.

\subsection{Method, scope and ethics}
\label{sec:eval-method}

\paragraph{Live measurements} All live measurements were taken on 12~October~2026 against the production channel (revision \code{b3fc91e}, \cref{sec:design}) from a client in a different cloud region from the service's (\code{us-central1}; 0.03\,s round trip), with a Developer-plan API key (concurrency limit~3), using the public API only. The harness (\code{experiments/} in the artefact) ran four experiments. \emph{Probe jobs}: a workload that sleeps for 3\,s (on \code{gpu-l4}, additionally one CUDA matrix product) submitted six times on each CPU profile and four times on the GPU profile with the SDK's default 2\,s polling and a 120\,s user timeout; and sixteen more on \code{cpu-small} that were never read until terminal, observed only through the list endpoint, which does not reconcile---four in sequence and twelve with a random $U(0,150)$\,s spacing added between submissions to decorrelate them from the reconciler's cadence. \emph{Replay}: the same idempotency key submitted four times---twice with the same body, once with a different body, once after the job was terminal. \emph{Cancellation}: a 240\,s workload cancelled 0, 1, 5, 20 and 60\,s after the submission response. \emph{Workloads}: eight numerical workloads from the repository's demonstrations (power iteration, dense eigendecomposition, Monte-Carlo, FFT, geometric Brownian motion, Laplace transform, DCT motion search, pure-Python primes), each scaled by $4\times$ and run once on each of the three CPU profiles. Every job record was then joined, read-only, with the server-side evidence the protocol relies on: the Firestore job document (launch, intent and settlement timestamps), the Cloud~Run execution and its single task (\code{createTime}, \code{startTime}, \code{completionTime}, conditions, counters), and the result object (worker-reported duration). All timestamps are the provider's or Firestore's; only the submit round trip is measured at the client. Medians are reported with ranges or inter-quartile ranges and with $n$; percentiles are linearly interpolated throughout, and a median over an even number of simulation seeds is the mean of the two middle values; with 4--16 jobs per cell they establish mechanisms and orders of magnitude, not distributions.

\paragraph{Production logs} The reconciler emits one structured event per run. We exported all 20{,}726 events of the 14.4 days preceding the measurements, together with the 1{,}042 reconciler executions still retained by Cloud~Run (2.8 days), and the events of the measurement window itself.

\paragraph{Scope and ethics} No customer job was present on the production channel during the measurements or during the fourteen days of logs---every active pointer the reconciler visited during the study was one of our 68 probe, replay, cancellation and workload jobs---so no customer data were observed and no customer was affected; the load stayed within the measuring account's plan limit of three concurrent jobs. The measurements were approved by the operator, and the findings of this section were reported to it on the day they were made. The released records are our own jobs, with account identifiers hashed, and the reconciler's run events, which carry no job or customer identity. At the time of writing the anchor change recommended below is proposed, not deployed.

\paragraph{Simulation} Q4 is answered with a discrete-event model of the settlement path (\cref{tab:simparams}) that reproduces the reconciler's scheduling rules (one lease, a 100-pointer page from a durable cursor on a ring, the 45\,s budget with 5\,s reserved for the commit, the 20\,s per-call cap, the 120\,s grace) and models opportunistic reconciliation as an API read every 2\,s for the polled fraction of jobs. The cost of a run is the sum of the calls the implementation makes: lease acquisition, the page query and two document reads per pointer, then per pointer one Cloud~Run read for a running job or, for a completing one, the reads, transactions and Ledger calls of settlement, and the cursor commit. Three inputs are calibrated on the measurements below (\cref{tab:simparams}, lower block): the per-call latencies (means fitted to the three measured run shapes; the log-normal dispersion $\sigma{=}0.5$ reproduces the running read's measured p99/median ratio of 3.7 at the cost of over-dispersing its bulk, whose p90/median is 1.24), the 90\,s delay between submission and container start, and the reconciler's \emph{cadence}, which is not the nominal one run per minute but the empirical sequence of start-to-start gaps between completed production runs (\cref{sec:eval-logs}); a run that would start while the previous run still holds the lease does nothing, as the deployed overlap rule prescribes, and a completion becomes visible to a read after a log-normal delay of 3.5\,s mean. Jobs arrive as a Poisson process and run for an exponentially distributed time with mean 300\,s; 2\% complete without an envelope. Each configuration is run with ten seeds, each replaying the gap sequence from a different offset, over a two-hour arrival window plus a four-hour drain; jobs unsettled at the end are right-censored; we report the median across seeds with its inter-quartile range. The model has no API-side capacity limit, and it replays a cadence measured with an empty ring.

\begin{table}[t]
\centering\footnotesize
\caption{Simulation parameters and calibration. Scheduling constants are the implementation's; latencies are fitted so that the model reproduces the three run shapes measured in production (lower block).}
\label{tab:simparams}
\setlength{\tabcolsep}{3pt}
\begin{tabular}{@{}p{4.3cm}p{3.7cm}@{}}
\toprule
Parameter & Value \\
\midrule
Lease / runtime / commit reserve; page; per-call cap & 75 / 45 / 5 s; 100 pointers; 20 s \\
Reconciler cadence & empirical 14-day gap sequence (median 83 s) or fixed 60 s; an overlapping run does nothing \\
Publication grace; SDK poll interval & 120 s; 2 s \\
Jobs & exp.\ duration, mean 300 s; $+$90 s start delay; 2\% resultless; 30\% split included/paid holds (2 Ledger calls) \\
Per-call means (log-normal, $\sigma{=}0.5$): Cloud Run read / Firestore txn / Firestore get / GCS read / Ledger call & 0.24 / 0.08 / 0.12 / 0.08 / 0.10 s \\
Lease + page query + cursor commit & 0.39 s \\
Arrival rates; polled fraction; seeds & 1--200/min (capacity sweep 5--56); 0, 0.5, 1; 10 \\
\midrule
\multicolumn{2}{@{}l@{}}{\emph{Calibration (model / measured):}} \\
Empty run & 0.39 / 0.39 s \\
Run visiting three running pointers & 1.83 / 1.82 s \\
Per running pointer & 0.48 / 0.48 s \\
Settlement visit (beyond the running read) & 0.58 / 0.53 s \\
\bottomrule
\end{tabular}
\label{tab:calib}
\end{table}

Q5 is analytical, using the billing formulas verified in \cref{sec:formal-smt} and the provider's published prices~\cite{gcp2026runpricing}.

\subsection{What a job costs and what is billed (Q1)}
\label{sec:eval-metering}

\begin{table*}[t]
\centering\footnotesize
\caption{Probe jobs on the production channel (medians; ranges in parentheses). Submit: client round trip of the submission call. Queue: execution create time to execution start time (= the task's scheduled time). Provisioning: from there to the task's start time (container start). Lifetime: the container's. User code: worker-reported. Billed: completion time minus the execution's start time, the quantity the intent freezes. Last column: billed time outside the container.}
\label{tab:live}
\setlength{\tabcolsep}{4pt}
\begin{tabular}{@{}lrrrrrrrr@{}}
\toprule
Profile & $n$ & Submit (s) & Queue (s) & Provisioning (s) & Lifetime (s) & User code (s) & Billed (s) & Outside container \\
\midrule
\code{cpu-small} & 22 & 1.33 & 9.5 & 88.2 (48--172) & 10.0 & 4.3 & 100.3 (58--185) & 89\% \\
\code{cpu-balanced} & 6 & 1.18 & 12.0 & 75.7 (43--134) & 8.5 & 3.9 & 85.3 (53--146) & 91\% \\
\code{cpu-highmem} & 6 & 1.17 & 9.9 & 66.2 (48--90) & 11.6 & 4.0 & 79.7 (59--106) & 85\% \\
\code{gpu-l4} & 4 & 1.27 & 11.3 & 60.2 (43--80) & 24.7 & 16.9 & 84.4 (75--107) & 74\% \\%
 
\bottomrule
\end{tabular}
\end{table*}

\begin{figure*}[t]
\centering
\includegraphics[width=\textwidth]{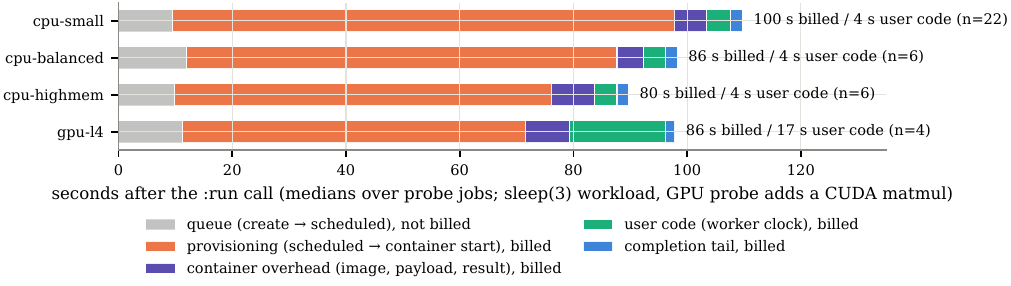}
\caption{Where a probe job's billed seconds go: sums of per-segment medians per profile, so the totals differ slightly from the medians of \cref{tab:live}. The provider sets an execution's \code{startTime} when it \emph{schedules} the task, 10--12\,s after \code{:run}; the container starts 60--88\,s later. \dyson{} meters from \code{startTime}, so the provisioning interval is billed although nothing of the user's ran.}
\label{fig:decomp}
\end{figure*}

\Cref{tab:live} and \cref{fig:decomp} decompose a probe job. The control plane is cheap: a submission costs the client 1.2\,s at the median (1.06--2.30\,s over 67 first submissions), of which about 0.3\,s is the API's fixed cost per authenticated request (a \code{POST /v1/estimate}, which touches no job, takes 0.30\,s; the network round trip is 0.03\,s). The provider is where the time goes. An execution is scheduled 10--12\,s after \code{:run}, and its container then takes a further 60--88\,s at the median (43--172\,s over 38 jobs; the twelve afternoon jobs were slower than the morning's) to start, on every profile, GPU included; the first execution of the day on each Job was among its slowest (132--134\,s of provisioning on the two capped jobs below; 67\,s of queue before scheduling, against 8--12\,s thereafter, on the GPU Job), a cold-start component that the medians exclude; once started, the container needs 8--12\,s on the CPU profiles (25\,s on the GPU profile, which imports PyTorch) to fetch the payload, run four seconds of user code and publish the result; the provider's completion record follows 1--3\,s later.

\begin{finding}[Metering anchor]
\label{find:anchor}
Cloud~Run's execution-level \code{startTime} is the time at which the provider \emph{scheduled} the single task, not the time at which its container started; the task resource's own \code{startTime} is the container start and is absent when the container never ran. \dyson{} anchors the metered duration at the execution's \code{startTime} (\code{\_execution\_timing} in \code{control\_plane.py}) and therefore bills the provider's provisioning interval. On the probe jobs that interval was 85--91\% of the billed \emph{seconds} on the CPU profiles and 74\% on the GPU profile; in \emph{credits}, because the one-minute minimum absorbs the first sixty seconds, the probe jobs paid 33--67\% more than the minimum at the median per profile (0--208\% across jobs) and 1.47$\times$ in total what a task-anchored intent would have charged, and two probe jobs whose provisioning alone exceeded their 120\,s user timeout were charged the full reservation ceiling, twice the minimum, for four seconds of work. The same anchor leaves the \emph{cancelled-before-start} decision of \cref{tab:decisions} reachable only in the few seconds before scheduling, which none of our five cancellations hit (\cref{sec:eval-settlement}).
\end{finding}

Three things bound the finding. First, it is deterministic: in all 66 execution records we joined that carry a task record, the execution's \code{startTime} equals the task's \code{scheduledTime}, and in all 62 whose container ran it precedes the task's \code{startTime}. Second, the provider's own meter appears to start at the container: its \code{billable\_instance\_time} metric for the four worker Jobs over the measurement window totals 199, 181, 238 and 60\,s (CPU small, balanced, highmem; GPU), of the order of the summed container lifetimes of the same executions (209, 187, 192 and 101\,s; the metric under-reports short-lived instances: the GPU Job's four containers lived 101\,s in total and it records 60\,s) and well below the 1{,}595, 1{,}237, 1{,}168 and 351\,s that \dyson{} metered; without a billing export this corroborates where the provider's meter starts, it is not an invoice. Third, the customer cannot see it: the public job record carries \code{duration\_seconds} and \code{execution\_started\_at} but not the container start. The reference point for calling this over-billing is the product's own published definition, which says that ``once compute starts, the one-minute minimum applies''~\cite{crossgl2026dysondocs}: the deployed anchor starts the meter before any compute starts, so the behaviour contradicts that clause (its companion phrases, ``settles measured execution'' and a release ``before \code{startTime}'', are satisfied under the provider's vocabulary) as well as the design intent of \cref{tab:decisions}. The fix is small and touches no invariant: anchor the intent at the task's \code{startTime}, treat an execution whose task record has no start time---or, as for one of our cancellations, no task record at all---as unstarted, and keep the execution's \code{completionTime} as the end (the execution-level \code{Started} condition is \emph{not} a substitute: it is set on cancelled executions whose container never ran, after their completion time). Every invariant of \cref{sec:formal} quantifies over the existence of one provider-authoritative duration, not its value, and the SMT properties take the duration as a free variable, so the change is a one-field change in the observation step and a new field to read from a provider resource the implementation does not yet read.

\paragraph{Granularity} \dyson{} meters $\max(60\,\text{s}, \text{completion} - \text{start})$, so for a job shorter than a minute the bill is the minimum whatever the anchor, and the anchor's cost appears as the amount by which provisioning pushes a job past the minute: with a task-anchored intent the only overhead is the container's own work (about 5\,s), the minute absorbs it, and a job of one minute or more pays within 10\% of its useful time; as deployed, with 78\,s (median) to 132\,s (90th percentile) of billed time outside the container, a one-minute job pays 2.3--3.2 times its useful time and a ten-minute job 13--22\% more. The provisioning interval also varied fourfold (43--172\,s) across otherwise identical probe jobs, so it is the largest source of variance in a short job's bill. The eight workloads of \cref{tab:bench} show the same at a larger scale---1.4--29\,s of user code billed as 35--117\,s, 0--96\% above the one-minute minimum in credits.

\begin{table}[t]
\centering\footnotesize
\caption{Eight repository workloads, scaled $4\times$, on the three CPU profiles: user-code seconds / credits captured. \emph{workload} marks a run whose child process was killed (memory): both were classified as workload failures and captured for their metered duration (one at the one-minute minimum, one at 76\,s). The router placed all eight on \code{cpu-small} from their declared requirements; the last column is the cheapest profile on which the run completed.}
\label{tab:bench}
\setlength{\tabcolsep}{2.5pt}
\begin{tabular}{@{}lrrrl@{}}
\toprule
Workload & \code{small} & \code{balanced} & \code{highmem} & Cheapest \\
\midrule
\code{bse\_power\_iteration} & 7 / 0.020 & 3 / 0.084 & 2 / 0.149 & small \\
\code{eigen\_dense} & \emph{workload} & 19 / 0.097 & 20 / 0.155 & balanced \\
\code{monte\_carlo\_pi} & 6 / 0.029 & 20 / 0.079 & 5 / 0.161 & small \\
\code{fft\_spectrum} & \emph{workload} & 7 / 0.054 & 8 / 0.197 & balanced \\
\code{gbm\_portfolio} & 17 / 0.027 & 15 / 0.067 & 16 / 0.229 & small \\
\code{laplace\_transform} & 4 / 0.020 & 3 / 0.071 & 4 / 0.192 & small \\
\code{dct\_motion\_search} & 29 / 0.039 & 28 / 0.063 & 19 / 0.168 & small \\
\code{pure\_python\_primes} & 2 / 0.028 & 7 / 0.054 & 1 / 0.133 & small \\%
 
\bottomrule
\end{tabular}
\end{table}

\subsection{Settlement latency, replay and cancellation (Q2)}
\label{sec:eval-settlement}

\paragraph{Marginal cost of settlement} Opportunistic reconciliation runs inside the client's reads. A \code{GET} on a terminal job (no reconciliation) takes 0.33\,s; a \code{GET} on a running job, which reads the execution from Cloud~Run, 0.51\,s at the median over 894 reads (p90 0.63\,s, p99 1.9\,s, maximum 5.7\,s); and the \code{GET} that settles a completed job---execution read, result read, intent transaction, Ledger capture, terminal write---0.86\,s (0.77--1.76\,s over 22 jobs). Settlement therefore adds about 0.35\,s of control-plane work to the read that performs it and about 0.2\,s to every read while the job runs; for a probe job polled every 2\,s over its 85\,s of provider time that is some 45 reads and 9\,s of provider-read work, almost all of it on reads that find the job still running. The scheduled reconciler pays a similar price: a run that visits three running pointers takes 1.8\,s against 0.39\,s for an empty run, or 0.48\,s per pointer (0.33--1.04\,s over 18 runs): two document reads and one Cloud~Run read.

\paragraph{Latency} For the 22 polled probe jobs the money was settled 4.8\,s after the provider's \code{completionTime} at the median (1.5--12.8\,s; p90 9.0\,s). The spread is not control-plane work but the delay before the completion record is \emph{visible} to a read---several seconds, occasionally more than ten; 14 of the 22 jobs' polls returned a stale running state after the recorded completion time, by up to 9.3\,s---which is the eventual-consistency behaviour that assumption A2 anticipates. The unpolled jobs are settled only by the scheduled reconciler: over the sixteen, 85\,s after completion at the median (inter-quartile range 76--98\,s, extremes 54 and 117\,s), with no difference between the four submitted back to back (67--83\,s) and the twelve submitted with random spacing (54--117\,s, median 92\,s). That is more than the cadence alone predicts: a completion at a random moment of the measured gap sequence waits 51\,s at the median (mean 56\,s, p95 126\,s) for the next run, and the calibrated model of \cref{sec:eval-capacity} gives about 65\,s. The visibility delay accounts for a few seconds of the difference; the rest is consistent with a run that arrives inside the delay, sees the execution still running and leaves the job for the following run, which the model's 3.5\,s mean lag under-represents; we take the measured value as the production figure and the model as the trend.

\paragraph{Replay} The first submission returned 202 in 1.52\,s; an exact replay returned 202 in 0.58\,s with the same job id and \code{submission\_replayed:\,true}; a replay with a different body returned 409 (``Idempotency-Key was used for a different job'') in 0.30\,s; a replay after the job had completed returned 202 in 0.33\,s with the terminal record. No second execution, hold or document was created, as \inv{I2} and \inv{I3} require.

\paragraph{Cancellation} Five cancellations of a 240\,s \code{cpu-small} workload were issued 0, 1, 5, 20 and 60\,s after the submission response. Every \code{POST /cancel} was accepted on the first attempt and the cancel was dispatched to Cloud~Run within 0.2\,s of the request in four cases (in the fifth it was recorded 15\,s later by the re-dispatch path); the provider marked the execution cancelled 7--16\,s after the request. In \emph{every} case---including the cancel issued 0\,s after the submission response, which reached the provider about 4\,s before it scheduled the task---the execution carried a \code{startTime}, so the intent recorded \code{execution\_started}, the decision was \emph{capture}, and the account paid the one-minute minimum (0.02 credits) for 2.4, 1.2, 9.4, 21.5 and 58.8\,s of ``execution'' during which, by the task record, no container ever started. This is \cref{find:anchor} seen from the cancellation side: the release branch for an unstarted cancellation is reachable only if the cancel lands in the roughly ten seconds (3--19\,s on the CPU profiles) between \code{:run} and scheduling and the provider honours it before stamping \code{startTime}, which none of our five did; five cancellations on one profile cannot show it is never reached, only that the common case does not reach it. The published guide promises that ``an exact cancellation before \code{startTime} releases the full hold at zero duration''~\cite{crossgl2026dysondocs}; with \code{startTime} stamped at scheduling, the promise is kept only for a cancel that lands in those few seconds. Settlement itself took 122--125\,s after the provider's completion record, because a cancelled execution publishes no result and the protocol waits out the 120\,s publication grace before it moves money. That wait is correct by the rules of \cref{tab:decisions}, and unnecessary: a task that never started cannot have published a result, and a task-anchored intent could release immediately.

\paragraph{Failure classification} Two of the 24 workload runs were killed by the kernel on \code{cpu-small} (a 6{,}000$\times$6{,}000 eigendecomposition and a 16M-point FFT in 512\,MiB). Both were classified \code{failed/workload} with the worker's envelope present, captured for their metered duration (59.5\,s, hence the minimum, and 76.0\,s), and settled by the client's next read, as the decision table prescribes. One opportunistic reconciliation in roughly two thousand raised a read-path exception (\code{dyson\_job\_reconcile\_failed}; the log line carries no error type); the job was marked \code{pending\_reconciliation} and the client's read 18\,s later settled it normally, the client seeing 200 throughout.

\subsection{The reconciler in production (Q3)}
\label{sec:eval-logs}

\begin{figure}[t]
\centering
\includegraphics[width=\columnwidth]{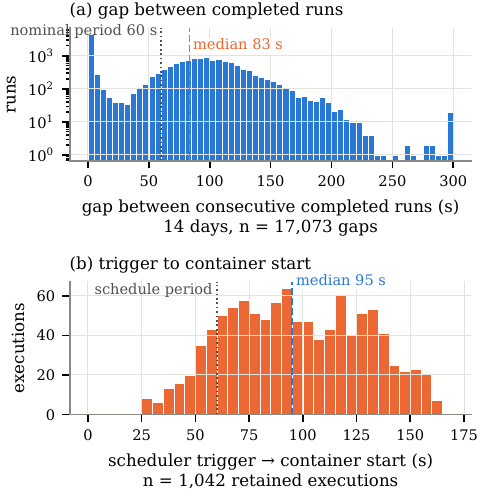}
\caption{Fourteen days of production reconciler runs. (a) The gap between consecutive completed runs is bimodal (log scale): a quarter of runs start within 5\,s of the previous one and the rest a median 97\,s apart, although the scheduler fires once a minute. (b) The cause is the provider's start delay, long and variable: it exceeds the schedule period for 86\% of executions and spans 71--122\,s between quartiles (the 2.8 days of executions Cloud~Run retains).}
\label{fig:cadence}
\end{figure}

Over the 14.4 days before the measurements the scheduler triggered 20{,}726 executions, 1.001 per minute; the retained execution records show the triggers 59.99\,s apart at the median (p1 41.6\,s, p99 78\,s). Not one of the 17{,}074 completed runs found a pointer to check: the production ring was empty for the whole fortnight, a measure of how early in its life the service is, and the reason Q4 needs a simulator. The empty run is cheap---391\,ms at the median, 1.3\,s at p99, 14.4\,s at most---and no run reached its deadline or stalled. What the logs do show is the cadence (\cref{fig:cadence}). A reconciler execution's container starts 95\,s after the trigger at the median (p10 56\,s, p90 139\,s, maximum 163\,s) and lives for 10\,s. Because that delay is not only longer than the period but variable---its inter-quartile range alone is 51\,s---consecutive executions overlap 40\% of the time, and in 17.6\% of all executions (3{,}652) the later one found the lease held and did nothing; 3{,}648 of those were logged within two seconds of a completed run. Of the 20{,}704 minutes in the window, 8{,}596 saw no run complete and 4{,}755 saw two or more. The gap between completed runs is therefore bimodal: 26\% below 5\,s, 17\% above 120\,s, a median of 83\,s (mean 72.8\,s; 97\,s among the gaps above 5\,s) and a maximum of 512\,s. The retained execution records tell the same story independently of the logs: 40\% of container starts fall within 5\,s of the previous one and the median gap between the rest is 99\,s. The lease serialised every overlap, no contention was ever recorded, and the revision's healthy-overlap rule (\cref{sec:design-reconcile})---introduced in September precisely because delayed starts had been turning into lease-write contention---kept the overlapping run from writing anything. The design rule we draw is that \emph{a scheduled job's period is a lower bound on its cadence, not its cadence}: the start delay is of the order of the period and varies by as much, so the interval between useful runs is a renewal process with a heavy right tail. The simulator replays the measured sequence.

During the measurement window the reconciler also emitted three \code{application\_failure} events of kind \code{pending\_reconciliation}, each with \code{alert\_required}. All three were benign: in two a visited job was a cancelled execution legitimately inside its 120\,s publication grace, in the third it was the job of the transient read-path error above. The classification is by design---a run that leaves any job pending is treated as a failed run---but it fires on normal protocol progress, so an operator who pages on it would be paged for every cancellation; a grace period and an in-flight cancellation are expected states and should be excluded from the count.

\subsection{Reconciler capacity and sensitivity (Q4)}
\label{sec:eval-capacity}

\begin{figure}[t]
\centering
\includegraphics[width=\columnwidth]{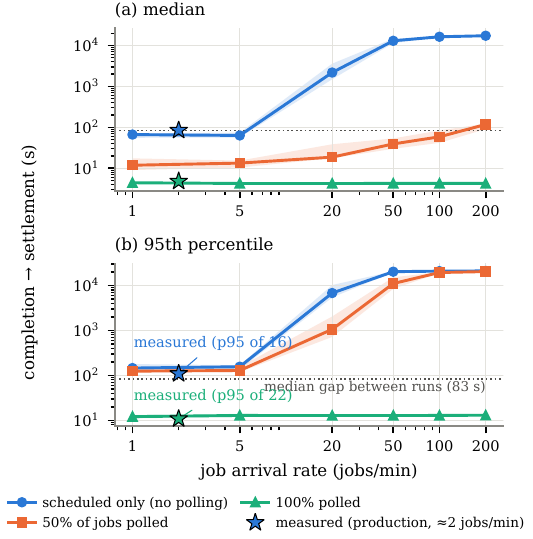}
\caption{Simulated settlement latency---provider completion to Ledger capture or release---against arrival rate (log--log; lines are medians over ten seeds, bands the inter-quartile range; jobs unsettled after the four-hour drain are censored there). Stars are the production measurements of \cref{sec:eval-settlement} at the roughly two jobs per minute of the measurement run. Without polling the scheduled reconciler settles a job within about one cadence interval at low load and degrades once active pointers exceed one page; polling settles the polled jobs at the next read.}
\label{fig:latency}
\end{figure}

\Cref{fig:latency} shows settlement latency under load. Without polling, the scheduled reconciler alone settles the median job 63--67\,s after completion at 1--5 jobs/min (inter-quartile range across seeds 56--74\,s; 95th percentile 146--157\,s), against 85\,s measured on the sixteen unpolled production jobs (\cref{sec:eval-settlement}). At 20 jobs/min the ring grows past one page (1{,}096 pointers at peak) and the median rises to 36\,min (IQR 25--60\,min across seeds; p95 113\,min), because a job is visited once per ring traversal and each traversal advances by at most one page per run: a full page costs 24\,s of the 40\,s budget in document reads alone, so a run visits about 29 pointers, 44\% of runs reach their deadline, and a quarter of scheduled executions find the lease held and do nothing. At 50 jobs/min a third of the two-hour burst is still unsettled after the four-hour drain, at 100 jobs/min two thirds. Define \emph{settlement capacity} as the highest arrival rate at which the scheduled path's median latency stays below ten minutes. On a finer, scheduler-only sweep (5--56 jobs/min; \code{capacity.json} in the artefact) the measured cadence gives 2.7\,min at 10 jobs/min and 12.5\,min at 14, so the capacity is about 10 jobs/min; the nominal one-minute cadence gives 35\,s at low load, 3.9\,min at 20, 13.8\,min at 28 and 76\,min at 50, so about 20 jobs/min. The provider's start delay costs the scheduled path about half its capacity. The spread across seeds at 20 and 50 jobs/min is wide because the seeds replay different stretches of a non-stationary gap sequence; the inter-quartile ranges carry it.

When the SDK polls, the picture inverts. Every polled job is settled by its own read at the first poll after the completion becomes visible, 4.3\,s at the median at every load level in the model (4.8\,s measured), because opportunistic reconciliation runs in the request path rather than on the shared ring; the 99th percentile sits at 124\,s, the 2\% of resultless completions that wait out the publication grace. With half the jobs polled the unpolled half still queue on the scheduler, but the ring is shorter and the scheduler-settled median falls from 36 to 6.6\,min at 20 jobs/min. The scheduled reconciler is thus a \emph{safety net}, sized for the jobs whose clients have gone away; the SDK's default polling is what makes settlement fast.

\begin{figure}[t]
\centering
\includegraphics[width=\columnwidth]{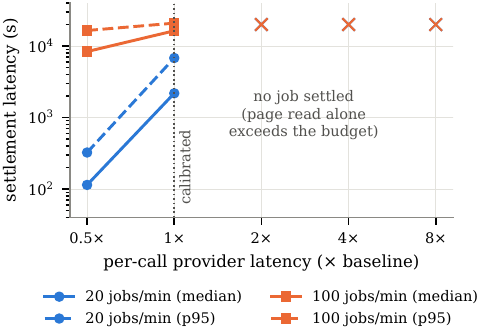}
\caption{Sensitivity of scheduler-only settlement latency to control-plane call latency (all calibrated per-call means scaled together; dashed lines are 95th percentiles; medians over ten seeds).}
\label{fig:sensitivity}
\end{figure}

\Cref{fig:sensitivity} shows the consequence of slower dependencies. Halving every per-call latency brings the 20 jobs/min median from 36 to 1.9\,min; doubling it makes the page read alone exceed the budget, so no pointer is ever visited and the reconciler stalls completely (the implementation reports this as a zero-progress deadline and fails the execution, which triggers alerting but not progress). For the current product the ceiling is comfortable: per-account concurrency is capped at 3 or 10, so a few hundred active pointers correspond to tens of simultaneously busy accounts, and polled clients remove themselves from the ring. For a larger tenant base, batching the page's document reads (Firestore's \code{get\_all}) would remove a fixed 24\,s from every full run, and partitioning the ring by a hash prefix into $k$ independent leases would multiply capacity by $k$ without changing any per-job transaction; neither is tested. These are projections from a model calibrated on one day's measurements of an idle service; their value is the shape of the curves and the location of the knee to within a factor of a few.

\subsection{Price against the provider's list price (Q5)}
\label{sec:eval-price}

The provider's list price for each shape (Cloud~Run~Jobs, Tier~1 region~\cite{gcp2026runpricing}) against what a \dyson{} customer pays per metered minute is tabulated in \cref{app:price}. The mark-up is 2.5--3.3$\times$ at the Developer allowance (\$29 for 200 credits a month, consumed first) and 1.5--1.9$\times$ at Growth (\$299 for 3{,}000 credits at the 0.85 multiplier); overage draws on shared paid credit packs at \$0.10--0.15 per credit, which do not expire~\cite{crossgl2026pricing}, so a customer's effective price lies between the two. It is a comparison of list prices, not a margin, since the provider's one-minute minimum, the controller reserve, the API, the reconciler, Firestore, storage, the Ledger and payment processing are all on \dyson{}'s cost side and unmetered. To these the deployed anchor adds the provisioning interval, which raised the probe jobs' bills by 33--67\% at the median over the one-minute minimum. The mark-up is set by the \emph{shape}, not by an estimate of the workload, so a routing mistake costs the customer up to $6\times$ per minute on the price list and, on the eight workloads of \cref{tab:bench}, 4.3--9.6$\times$ in credits between \code{cpu-small} and \code{cpu-highmem} for the same user code; two of the eight, however, could not complete on the profile the router chose from their declared requirements. This is the strongest argument for improving the router (\cref{sec:discussion}).

\section{Discussion}
\label{sec:discussion}

\subsection{What the analysis does and does not establish}

The exhaustive check of \cref{sec:formal} is a check of a \emph{model} under stated assumptions, not a proof about the Python code, and what it establishes should be stated at its exact strength: the money properties---at most one capture, only for a provider-recorded execution, only from a frozen intent---hold in every configuration we examined, including the counterfactual ones that break liveness (without A4 a duplicate hold can be opened, but not captured); the completeness properties---every started execution is eventually charged and every job eventually settles---hold under A1, A4, A5 and the hold outliving settlement. ``Exactly-once'' in the title is the conjunction, and the second conjunct is conditional. Three things narrow the gap. First, every transition in the model is mapped to the implementation function it abstracts (\code{TRANSITION\_MAP.md} in the artefact), and with one exception the abstraction is coarse in the direction of \emph{more} interleavings (every durable step is a separate transition; processes may stop anywhere), so a protocol-level race in the code that the model does not exhibit would have to be one the model cannot express---for instance a bug inside a single Firestore transaction's logic, which the unit tests cover far better than a model could. The exception is the reconciler's observation step, collapsed into one transition on the strength of the claim transaction's re-validation (\cref{sec:formal-model}); a stale-read race that slipped past that re-validation would be invisible to the model. The environment transitions, too, were first written from the implementation's comments and only then corrected against the provider's records, which is how the model came to encode the designers' reading of \code{startTime} before the measurements overturned it. Driving the implementation over its fakes along the model's traces---model-based conformance testing---is the natural way to close both gaps, and we have not done it. Second, a subset of the model's invariants---capacity accounting (\inv{I7}), terminal consistency (\inv{I8}), intent exactness and phase deadlines---are the predicates the release auditor enforces on production data (\cref{sec:design-release}), so for that subset the model says the invariants are preserved by every interleaving and the auditor says they hold in every persisted record; the provider-facing invariants (\inv{I1}, \inv{I4}--\inv{I6}) have no production counterpart, because the auditor does not read Cloud~Run or the result objects. Third, the two model findings show that the method has teeth: neither was known to us before the modelling, both have small, verifiable mitigations, and neither was within reach of unit tests over fakes. The third finding is of a different kind: it is not a protocol flaw but a wrong choice of \emph{which} provider timestamp to copy, invisible to the model (which quantifies over the existence of a provider-authoritative duration, not its value), invisible to the unit tests (whose fakes stamp \code{startTime} when the container starts), and visible only once the live timestamps of an execution and of its task were placed side by side.

What the analysis cannot establish is anything about the provider's actual behaviour. A1 (list completeness within 1{,}800\,s) and the eventual agreement of \code{completionTime} with the counters are empirical properties of Cloud~Run recorded in the implementation's comments as observations; we are not aware of a written provider guarantee for either, and the measurements add two more such properties: an execution's \code{startTime} is stamped at scheduling, and its completion record becomes readable several seconds, occasionally more than ten, after the time it carries. The defensive posture of the code---keep polling, keep the hold, raise an incident---is the right one for an oracle whose contract is observed rather than specified, and it is why the protocol degrades to \emph{delayed} rather than \emph{wrong} billing when an assumption fails. The one exception is A5, where failure is silent and in the customer's favour, which is exactly why Finding~\ref{find:stall} matters commercially.

\subsection{Why routing is conservative}

Two things about the first design should be kept apart. Its billing defects (\cref{sec:formal-legacy}) follow from \emph{where} it metered---in the client---and would have been present with any router; the language-model router was a separate choice, and the repository suggests an honest reason for it: routing was the most \emph{visible} part of the product, and evaluating it would have required a cost oracle the system did not have. We did not evaluate the retired router and make no claim about its placement quality. The GA router routes on four declared facts and is a pure, monotone function of the request, so the ceiling announced by \code{/v1/estimate} is the ceiling the Ledger holds and a customer can reason about it. What it gives up is placement quality: \cref{sec:eval-price} shows that a shape mistake costs up to $6\times$ per minute, while \cref{sec:eval-metering} shows that for jobs under a minute the shape is irrelevant because the minimum dominates. The economically interesting region is jobs of several minutes with uncertain memory or parallelism, for which the literature offers runtime predictors that need a few profiling runs~\cite{venkataraman2016ernest,alipourfard2017cherrypick,yu2021habitat,eismann2021sizeless}. Such a predictor fits the protocol cleanly: it would change only \code{route\_profile} and no settlement invariant, because the protocol never trusts the router for anything but compatibility. Learned routing \emph{between} models~\cite{ong2024routellm,chen2023frugalgpt} is a different problem, but the same discipline applies: a router may optimise cost, never authorise it.

\subsection{Limitations}

\emph{Single provider, single region, trusted oracle.} Correctness rests on Cloud~Run's timestamps and one-task counters. A provider that reported a wrong \code{startTime} would be believed---and Finding~\ref{find:anchor} is the case of a provider that reports a \emph{different} \code{startTime} from the one the designers assumed. Verifiable resource accounting~\cite{sekar2011verifiable} or a tamper-evident execution log of the kind accountable virtual machines provide~\cite{haeberlen2010accountable} would require cooperation the provider does not offer; the practical mitigation is the worker's own monotonic duration, which the protocol records but, correctly, never bills from.

\emph{Serial reconciler on a slow schedule.} \Cref{sec:eval-capacity} quantifies the ceiling and shows that the provider's start delay costs about half of it. Sharding the ring is straightforward but changes the lease and conflict-index proofs, and we have not done it; running the reconciler as a long-lived service instead of a scheduled Job would remove the start delay but reintroduce the liveness questions that the Job's bounded lifetime answers for free.

\emph{Granularity and reservation pressure.} The one-minute minimum and the $\text{timeout}+6{,}330$\,s hold are inherited from the provider and from the protocol's own deadlines: a customer who submits with a conservative timeout has that much credit held until settlement, minutes after completion in the nominal case but up to 1.76\,h plus the timeout if settlement stalls.

\emph{Evidence base.} The unit tests (600 functions, 898 collected cases, all passing at the deployed commit) run over hand-written fakes; there are no emulator-backed integration tests or property-based tests in the repository, and the release acceptance runner probes only the \code{cpu-small} profile. The live measurements of \cref{sec:eval} are a single day's run of 68 jobs from one account at one load level, enough to establish the anchor finding (which is deterministic) and the order of magnitude of each cost, not to characterise their distributions; the production ring was empty throughout the fortnight of logs we examined---no customer job ran during the study, so the bills of \cref{sec:eval-metering} are our own and the statement that customers are charged for provisioning is a statement about the code, confirmed on probe jobs, not a count of affected customers---and the capacity results rest on the calibrated model, whose limits \cref{sec:eval-capacity} states.

\subsection{How much of this is Cloud Run?}
\label{sec:discussion-generality}

The assumptions and both empirical findings are stated against one provider, so it is fair to ask what carries over. A1 (an execution that exists is listable within a bound), A2 (completion becomes visible eventually) and A4 (an idempotent reservation) are properties any job primitive and any ledger either offers or does not, and the protocol's response to each---keep the hold, keep polling, derive the key from the job---does not depend on the provider. A3 and the publication grace exist because the result channel (object storage) is separate from the execution channel; they disappear only if the provider returns results in-band. A5 is a property of the controller's own runtime, not of the provider. Finding~\ref{find:anchor} generalises as a question to ask of any primitive: \emph{which of its start timestamps marks the container, and which marks scheduling?} Kubernetes exposes three---\code{Job.status.startTime}, ``when the job controller started processing a job''; \code{Pod.status.startTime}, ``acknowledged by the Kubelet \ldots before the Kubelet pulled the container image(s)''; and the container's \code{state.running.startedAt}~\cite{k8s2026jobapi}---of which only the last is the container start, so a Kubernetes-backed service that anchored on the Job or Pod field would, by the documentation, bill image pulls as \dyson{} bills provisioning. AWS Batch, by contrast, moves a job to RUNNING only ``after the container image is pulled and the container is up and running'' and states that the preceding STARTING state ``is not included in timeouts; duration starts at RUNNING''~\cite{aws2026batchstates}, so a service anchored on the transition into RUNNING would be task-anchored by default. We have measured neither; the point is that the field a provider calls ``start'' is a contract to be read, not assumed. Of the design rules below, (1)--(9) and (11) are provider-independent---(5) in its form, though its constants (the page bound and the 1{,}800\,s grace) are calibrated to this provider---while (10) is a consequence of using a scheduled, at-least-once job primitive as the controller's own runtime and would change for a long-lived service.

\subsection{Design rules}

For teams building a metered job service on an at-least-once cloud primitive we distil the following rules. Each traces to a failure of the legacy design, a transition or counterexample of the model, or a measurement of \cref{sec:eval}, except (3) and (6), which are design choices of the implementation that the model takes as given. (1) \emph{Reserve before you launch and capture only after the provider says it is over}; everything between is a hold, never a charge. (2) \emph{Bind one job to one execution to one result} with a private identity carried in the execution's environment and the result's envelope; never trust names alone. (3) \emph{Make results create-only} so that first-writer-wins is enforced by storage, not by code. (4) \emph{Freeze the decision before moving money}, in the same transaction that changes state, so that every retry replays a decision instead of re-deciding. (5) \emph{Treat absence as a claim that needs proof}: an exhausted, bounded listing plus a grace long enough to cover your own worst-case launch path---and, because Finding~\ref{find:stall} shows that a grace alone cannot bound a launch path, fence the launch with a deadline the launcher re-checks (or the worker enforces) rather than with time alone. (6) \emph{Never repair identity drift automatically}; fail closed and let an audit that cannot mutate decide. (7) \emph{Let clients accelerate but never authorise settlement}: opportunistic reconciliation on reads makes the common case fast while a scheduled pass guarantees eventual settlement for clients that disappear. (8) \emph{Model it}: a model of a few hundred lines surfaced an assumption nobody had written down and an inconsistency between two deadline systems, neither visible in production until it costs money. (9) \emph{Measure the oracle before you meter from it}: the third finding came from joining one execution record with its task record, an afternoon's work that would have shown, before launch, that the chosen anchor bills the provider's queue. (10) \emph{Treat a schedule as a lower bound}: a one-minute Cloud~Run schedule delivered one useful run every 83\,s at the median, with pairs and gaps, so any deadline derived from the period must be derived from the measured cadence instead. (11) \emph{Expose the evidence you bill from}: a customer who can read the provider timestamps the intent froze, next to the worker's own clock, can audit a bill; \dyson{}'s public record carries the metered duration and the start time but not the container start, so a customer could have noticed that four seconds of work cost eighty, but not why.

\section{Related Work}
\label{sec:related}

\paragraph{Serverless platforms and their economics} The Berkeley view~\cite{jonas2019berkeley} and its CACM successor~\cite{schleiersmith2021what} frame serverless as fine-grained, pay-per-use compute with the provider responsible for resource management; Hellerstein et al.~\cite{hellerstein2019serverless} catalogue what current platforms give up to get there. Measurement studies have characterised provider behaviour from the outside---cold starts, instance reuse, contention, delivered CPU~\cite{wang2018peeking,manner2018cold,scheuner2020faas}---and from the inside~\cite{shahrad2020serverless}; Eismann et al.\ survey when serverless is the right choice~\cite{eismann2021serverless}. Benchmark suites~\cite{copik2021sebs} and configuration advisors~\cite{eismann2021sizeless,akhtar2020cose,mahgoub2022orion} optimise the \emph{customer's} cost on a given platform. \dyson{} sits one layer up: a customer of such a platform that resells it by the minute, whose problem is the correctness of its own bill.

\paragraph{Isolation and GPU serving} Firecracker~\cite{agache2020firecracker} and gVisor~\cite{young2019gvisor} isolate functions at the VM and syscall-interposition layers; snapshot restoration attacks the cold start~\cite{ustiugov2021vhive}. \dyson{} inherits the provider's isolation and adds a credential-free, egress-restricted worker whose only authority is two signed URLs. Clipper~\cite{crankshaw2017clipper}, Clockwork~\cite{gujarati2020clockwork} and INFaaS~\cite{romero2021infaas} serve models with latency objectives, and ServerlessLLM~\cite{fu2024serverlessllm} and DGSF~\cite{fingler2022dgsf} bring GPUs into the serverless model by sharing them across requests; \dyson{}'s \code{gpu-l4} profile is coarser---one bounded job, one L4, up to 55 minutes---because its unit of sale is a metered job.

\paragraph{Choosing a configuration} Ernest~\cite{venkataraman2016ernest}, CherryPick~\cite{alipourfard2017cherrypick} and Habitat~\cite{yu2021habitat} predict runtime or cost across machine shapes from a few profiling runs, and Sizeless~\cite{eismann2021sizeless} does so for function memory sizes; any of them could replace \dyson{}'s threshold router without touching the settlement protocol (\cref{sec:discussion}). The retired design's language-model voting is closer to LLM routing~\cite{ong2024routellm,chen2023frugalgpt}, where a cheap model decides which expensive model to call; we know of no evaluation of language models as hardware routers.

\paragraph{Billing correctness and accountability} Jellinek et al.~\cite{jellinek2014billing} measured inconsistencies between what clouds bill and what they deliver and called for research on billing systems; Sekar and Maniatis~\cite{sekar2011verifiable} propose verifiable resource accounting, and accountable virtual machines~\cite{haeberlen2010accountable} make an execution's log tamper-evident so that a remote party can audit it. \dyson{} is on the other side of that relationship---it must produce a bill it can defend from evidence a provider does not sign---and its answer is procedural rather than cryptographic.

\paragraph{Exactly-once, idempotency and escrow} The protocol's building blocks are classical: escrow transactions~\cite{oneil1986escrow} hold a bounded quantity for later settlement; sagas~\cite{garciamolina1987sagas} compensate rather than roll back; the reserve-then-capture shape is the try--confirm/cancel pattern of Pardon and Pautasso~\cite{pardon2011tcc} and the authorise-and-capture flow of card payments; Helland on idempotence and on entities that cooperate without distributed transactions~\cite{helland2012idempotence,helland2016beyond} and Kleppmann on fencing~\cite{kleppmann2017ddia} describe the retry and stale-writer problems that Findings~\ref{find:stall} and \ref{find:ttl} instantiate. The closest systems work gives exactly-once \emph{effects} to serverless code on an at-least-once substrate: Beldi~\cite{zhang2020beldi} and Boki~\cite{jia2021boki} log and replay stateful function workflows so that retries are idempotent, AFT~\cite{sreekanti2020aft} interposes a fault-tolerance shim that guarantees atomic visibility of a function's writes, and Durable Functions and Netherite~\cite{burckhardt2021durable,burckhardt2022netherite} give replayable orchestrations deterministic, exactly-once-effect semantics. Those systems own the state their functions touch; \dyson{} owns neither of the two things that matter---time is recorded by the provider and money by an external ledger---so its contribution is the discipline for a controller that may only \emph{copy} evidence from one authority into a frozen decision for the other: the private launch identity, the exhaustive-absence rule with its grace, the immutable settlement intent and the read-only audit, composed around an eventually consistent execution oracle, with an explicit statement of which assumptions each invariant needs.

\paragraph{Formal methods in cloud control planes} Amazon's use of TLA$^+$~\cite{lamport2002specifying} on S3, DynamoDB and EBS~\cite{newcombe2015formal} and the lightweight, executable specifications used for ShardStore~\cite{bornholt2021lightweight} established that exhaustive checking of small models finds real bugs in large systems. Our checker is deliberately executable Python so that each transition can cite the code it abstracts, in the spirit of~\cite{bornholt2021lightweight}; \cref{sec:formal-findings} adds a modest data point to the same thesis.

\section{Conclusion}
\label{sec:conclusion}

Selling compute by the minute on a cloud provider's at-least-once job primitive is a billing problem before it is a scheduling problem. \dyson{} solves it with a reserve--execute--reconcile protocol whose central idea is that the control plane holds only frozen, replayable decisions between the party that measures time (the provider) and the party that moves money (the Ledger), treating the provider as an authoritative but eventually consistent oracle whose silence must be proven, not assumed. We extracted the protocol from the shipped code, verified nine invariant families exhaustively with two checkers, made its environment assumptions explicit by breaking them one at a time, found one implicit assumption and verified a mitigation that narrows it, quantified one inconsistency, measured the protocol on the production service, and quantified the price of safety with a model calibrated on those measurements. The measurements also delivered the paper's most consequential finding, which no model built from the implementation's reading of the provider would have found: the protocol charges at most once and only from provider evidence, and it still over-bills, because the provider timestamp it copies marks scheduling rather than execution. Correctness of the money movement and correctness of the measurement are separate properties; the second has to be established against the oracle itself. The next steps are concrete: anchor the intent at the task's start, adopt the deadline re-check, reconcile the audit deadlines with the reservation lifetime, exclude expected states from the reconciler's failure count, and---once the metering is trusted---spend the saved attention on a router that is actually cost-aware.

\appendices
\section{Model state variables}
\label{app:state}
\Cref{tab:modelstate} lists the state of the explicit-state model of \cref{sec:formal-model} against the implementation fields each variable abstracts.

\begin{table}[!t]
\centering\footnotesize
\caption{State variables of the explicit-state model and the implementation fields they abstract.}
\label{tab:modelstate}
\setlength{\tabcolsep}{3pt}\scriptsize
\begin{tabular}{@{}>{\raggedright\arraybackslash}p{3.0cm}>{\raggedright\arraybackslash}p{5.3cm}@{}}
\toprule
Model variable & Implementation field(s) \\
\midrule
\code{status}, \code{stage} & \code{status}, \code{submission\_stage} \\
\code{op\_known}, \code{exec\_known} & \code{operation\_name}, \code{execution\_name} \\
\code{started\_persisted} & \code{execution\_started(\_at)} written while running \\
\code{cancel\_requested}, \code{cancel\_dispatched} & \code{cancellation\_requested\_at}, \code{cancellation\_\allowbreak dispatched\_at} \\
\code{grace\_begun} & \code{result\_missing\_observed\_at}, \code{result\_grace\_expires\_at} \\
\code{intent}, \code{intent\_started}, \code{intent\_result} & \code{settlement\_intent.\allowbreak billing\_action}, \code{.execution\_started}, \code{.result\_available} \\
\code{billing\_status} & \code{billing\_status} \\
\code{pointer}, \code{counter} & \code{dysonActiveJobs/\{job\}}, \code{dysonUsers/\{hash\}.\allowbreak active\_job\_count} \\
\code{payload} & payload object (create-only) \\
\code{hold}, \code{captures}, \code{holds\_created}, \code{extra\_live\_holds} & Ledger reservation state (\emph{none}, \emph{reserved}, \emph{captured}, \emph{cancelled}, or \emph{expired} in the hold-expiry counterfactual), saturating counters of captures applied and holds created, and the duplicate-hold flag of the $\neg$A4 configuration \\
\code{execution}, \code{outcome}, \code{exec\_started} & Cloud Run execution; counters; \code{startTime} \\
\code{run\_requests}, \code{executions\_created}, \code{cr\_cancel\_sent} & saturating counts of \code{:run} calls issued and executions created (\inv{I6}); whether a cancel reached the provider \\
\code{completion\_visible}, \code{listed} & \code{completionTime} visibility; presence in \code{executions.list} \\
\code{result}, \code{result\_after\_grace} & result envelope \code{ok}; GCS \code{timeCreated} vs grace expiry \\
\code{api\_pc} & handler position between \code{claim\_job\_launch} and \code{:run} \\
\code{submission\_expired}, \code{launch\_grace\_\allowbreak elapsed}, \code{grace\_expired} & 300 s, 1{,}800 s and 120 s clocks \\
\bottomrule
\end{tabular}
\end{table}

\section{SMT property list}
\label{app:smt}
\Cref{tab:smt} lists the Z3 queries of \cref{sec:formal-smt}; P8 is the optimisation behind Finding~\ref{find:ttl}, and the paragraph after the table gives the phase budgets it maximises over.

\begin{table}[!t]
\centering\footnotesize
\caption{Z3 queries over the admissible domain (rates $\{0.02, 0.05, 0.12, 0.30\}$, multipliers $\{1.0, 0.85\}$, timeout $\in[10,3600]$, duration $\ge 0.1$). \textsc{unsat} means no counterexample exists.}
\label{tab:smt}
\begin{tabular}{@{}llp{4.6cm}@{}}
\toprule
Id & Verdict & Property \\
\midrule
P1 & unsat & $\min(\mathrm{est}(d), \mathrm{est}(T)) \le \mathrm{est}(T)$ for every provider duration $d$ \\
P2 & unsat & $d \le T \Rightarrow$ charge $=\mathrm{est}(d)$ \\
P3 & unsat & charge $\ge$ one minute at the discounted rate \\
P4 & unsat & $\mathrm{est}(T) \le \max(1, T/60)\cdot\mathrm{rate}$ \\
P5a & unsat & included $+$ paid $=\mathrm{est}(T)$ \\
P5b & unsat & each capture $\le$ its hold; captures sum to the charge \\
P6a & unsat & lifetime $= T + 6{,}330$ \\
P6b & unsat & lifetime $\le 86{,}400$ \\
P7 & unsat & nominal-path settlement $\le$ hold expiry (and sat: a schedule attains equality) \\
P8 & \emph{gap} & chained phase deadlines exceed expiry by $\le 7{,}650$\,s \\
P9 & unsat & duration $=\max(0.1, \mathrm{end}-\mathrm{start}) \ge 0.1$ \\
\bottomrule
\end{tabular}
\end{table}

\paragraph{Phase budgets used by P8} The release auditor's \code{active\_job\_lifecycle\_deadline} is transcribed as four phase deadlines, each tested at the moment the phase ends: the hold is created at most 60\,s before the job document and at most 5\,s after it; the launch claim must occur within $300 + 120$\,s of creation (submission deadline plus recovery allowance); the execution must complete within $1{,}800 + T + 300 + 120 + 3{,}600 + 120$\,s of the launch claim (launch grace, user timeout $T$, controller reserve, publication grace, settlement grace, recovery); the intent must be claimed within $3{,}600 + 120$\,s of the publication grace expiring; and the Ledger must be settled within $3{,}600 + 120$\,s of the claim. The reservation lifetime is $T + 6{,}330$\,s $= 300 + 1{,}800 + T + 300 + 120 + 3{,}600 + 120 + 60 + 30$ (one settlement grace, plus the hold's lead and the cancel-dispatch allowance). Maximising settlement time minus expiry over these constraints gives $+7{,}650$\,s for any $T$: the chain admits two more hour-long settlement graces, three more recovery allowances and a second publication grace than the lifetime contains ($7{,}200 + 360 + 120$\,s), less the 30\,s dispatch allowance that only the lifetime contains.

\section{Counterexample traces}
\label{app:traces}
\paragraph{Non-quiescent settled states} In the three configurations that release on a lost \code{:run} response (release on first miss, zombie handler, and M-A) the checker reports four settled terminal states in which an environment-independent step remains enabled: the late \code{:run} of the stalled handler against the terminal row (\code{api.run\_ok\_after\_terminal}). Every other configuration has none.

\paragraph{Counterexample for Finding~1 (bounded stall)} (configuration ``Zombie API handler'', \inv{I4}, nine steps): \code{api.reserve} $\to$ \code{api.create\_job} $\to$ \code{api.write\_payload} $\to$ \code{api.claim\_launch} $\to$ \code{env.launch\_grace} $\to$ \code{api.run\_response\_lost} $\to$ \code{cr.start} $\to$ \code{worker.publish\_fail} $\to$ \code{rec.ledger\_cancel\_not\_found}. After the last step the hold is cancelled while a started execution holds a valid envelope; the job is then terminalised as \code{failed/infrastructure} and the execution is never billed. (Had the \code{:run} response been received, the persisted operation would have yielded the execution name and the release branch would not have been reached; the model honours this.) The release-then-late-launch ordering is reachable through the transition \code{api.run\_ok\_after\_terminal}, whose Firestore write is a no-op on the terminal row. With mitigation M-B the sixth step is disabled because \code{launch\_grace\_elapsed} holds, and the state space contains no violating state.

\paragraph{Counterexample for the non-idempotent Ledger} (\inv{I2}): \code{api.reserve} $\to$ \code{api.reserve\_dup}. Two live holds exist for one job before the document is created; in the implementation this cannot occur because the reservation key is derived from the job id and the Ledger returns the existing live hold.

\paragraph{Legacy design traces} (\cref{sec:formal-legacy}): \inv{I4}: \code{start\_vm} $\to$ \code{post\_run} $\to$ \code{execute} $\to$ \code{client.crash}. \inv{I1}: \code{start\_vm} $\to$ \code{post\_run} $\to$ \code{execute} $\to$ \code{poll\_result} $\to$ \code{measure\_wall\_clock} $\to$ \code{deduct}. \inv{I2}: the same prefix followed by a second \code{deduct} after a lost response.

\section{Price against the provider's list price}
\label{app:price}
\Cref{tab:price} supports \cref{sec:eval-price}. The ratio compares list prices only; it is not a margin.

\begin{table}[!t]
\centering\footnotesize
\caption{Per-minute provider list cost of each profile's shape (Cloud Run Jobs, Tier~1 region: \$0.000018/vCPU-s, \$0.000002/GiB-s, \$0.0001867/L4-s~\cite{gcp2026runpricing}) against \dyson{}'s price at the Developer allowance (\$29 for 200 credits) and the Growth allowance (\$299 for 3{,}000 credits with the 0.85 multiplier).}
\label{tab:price}
\begin{tabular}{@{}lrrrrr@{}}
\toprule
Profile & Provider & Developer & $\times$ & Growth & $\times$ \\
\midrule
\code{cpu-small} & \$0.00114 & \$0.00290 & 2.5 & \$0.00169 & 1.5 \\
\code{cpu-balanced} & \$0.00240 & \$0.00725 & 3.0 & \$0.00424 & 1.8 \\
\code{cpu-highmem} & \$0.00528 & \$0.01740 & 3.3 & \$0.01017 & 1.9 \\
\code{gpu-l4} & \$0.01744 & \$0.04350 & 2.5 & \$0.02542 & 1.5 \\
\bottomrule
\end{tabular}
\end{table}

\section{Artefact layout}
\label{app:artefact}
The ancillary files (\code{anc/}) are organised as follows; \code{anc/README.md} gives the exact commands. \code{model/}: \code{dyson\_model.py} (explicit-state checker; reproduces every row of \cref{tab:results} in about ten seconds), \code{run.log}, \code{TRANSITION\_MAP.md} (each of the 48 transitions mapped to the implementation function it abstracts), \code{legacy\_model.py}, \code{billing\_smt.py}, and \code{tla/} with \code{DysonSettlement.tla}, one \code{.cfg} and \code{.log} per configuration, \code{run\_tlc.py}, \code{tlc\_results.json} and the \code{-continue} summaries. \code{sim/}: \code{reconciler\_sim.py}, \code{reconciler\_gaps.json} (the 14-day start-to-start gap sequence), \code{sweep*.json}, \code{sensitivity*.json} and \code{capacity*.json}. \code{experiments/}: the harness (\code{run\_dyson\_experiments.py}, \code{workloads.py}, \code{run\_matrix.sh}, \code{run\_unpolled2.sh}), the read-only join and collectors (\code{enrich\_live.py}, \code{collect\_gcp.py}, \code{collect\_reconciler\_execs.py}), the analyses (\code{analyse\_live.py}, \code{analyse\_logs.py}) and \code{data/} with the raw records. \code{figures/make\_figures.py} regenerates every figure, and \code{review/numbers\_audit.py} recomputes every number stated in the paper from these files.

\section*{Acknowledgment}
The authors thank their CrossGL colleagues for the engineering work behind \dyson{} 1.0.1 and for access to the release evidence analysed here. AI-assisted tooling (Anthropic Claude: Claude Fable~5.1 and Claude Opus~5.5, October 2026) was used under the authors' direction to survey the codebase and documentation; to draft the explicit-state checker (\code{model/dyson\_model.py}), its TLA$^+$ transliteration, the Z3 script, the simulator, the measurement harness and the analysis scripts; to run the live measurements, model checks and simulations; and to draft and revise the prose of every section. The authors defined and directed the study, reviewed the code, data and text, and take full responsibility for all technical claims, code and text.

\section*{Declarations}
\paragraph{Competing interests} All authors are affiliated with CrossGL, the company that builds, operates and sells the service studied, and have a financial interest in it. The company had no veto over the findings; the metering finding (\cref{find:anchor}) is adverse to its short-term revenue and was reported to it on the day it was made.
\paragraph{Code and data availability} The artefact (checkers with TLC configurations and logs, SMT script, simulator with the 14-day cadence sequence, harness, analysis scripts, and the raw records of the 68 jobs and 20{,}726 reconciler events with account identifiers hashed and secrets removed) is released with this preprint as arXiv ancillary files (the \code{anc/} directory of the source; layout in \cref{app:artefact}) under the MIT licence. The \dyson{} service code is proprietary and not released; the paper quotes the identifiers and constants needed to check its claims.

\IfFileExists{IEEEtran.bst}{\bibliographystyle{IEEEtran}}{\bibliographystyle{ieeetr}}
\bibliography{refs}

\end{document}